\pdfoutput=1

\documentclass{article}

\usepackage{microtype}
\usepackage{graphicx}
\usepackage{subfigure}
\usepackage{booktabs} 
\usepackage{xcolor}
\usepackage{xspace}
\usepackage[T1]{fontenc}
\usepackage{mathptmx}
\usepackage[scaled=0.92]{helvet}
\usepackage{microtype}
\usepackage{graphicx}
\usepackage{amsmath,amssymb}
\usepackage{booktabs}
\usepackage{xcolor}
\usepackage{xspace}
\usepackage{enumitem}

\newcounter{packednmbr}

\usepackage[hidelinks]{hyperref}
\usepackage{url}
\usepackage{caption}
\usepackage{hyperref}
\newcommand{\toolName}{\textsc{SpecLM}\xspace}
\usepackage{colortbl}
\definecolor{oursrow}{HTML}{EDEDED}
\definecolor{benchrow}{HTML}{E6EDF7}
\usepackage{multirow}
\newcommand{\methodsep}{\arrayrulecolor{black!25}\specialrule{0.4pt}{0pt}{0pt}\arrayrulecolor{black}}
\newcommand{\oursrow}{\rowcolor{oursrow}}
\newcommand{\std}[1]{\,{\scriptsize\color{black!55}$\pm$#1}}

\newcommand{\rhat}{\hat{r}}

\usepackage[accepted]{mlsys2025}
\makeatletter
\renewcommand{\Notice@String}{\textit{Preprint.}}
\makeatother
\usepackage{etoolbox}
\usepackage{algorithm}
\usepackage{algorithmic}
\definecolor{specbg}{HTML}{D6E6F8}
\definecolor{corrbg}{HTML}{FBE3C8}
\newcommand{\algfont}{\fontfamily{txtt}\selectfont}
\newcommand{\algc}[1]{{\algfont #1}}
\providecommand{\algorithmicfunction}{\textbf{function}}
\makeatletter
\newcommand{\algsize}{\footnotesize}
\newcommand{\alg@body}{}
\newcommand{\algnote}[1]{\hfill$\triangleright$~#1}
\newcommand{\algstyle}{\small\setboolean{ALC@noend}{true}\def\alg@body{\algsize}%
  \let\algorithmiccomment\algnote}
\expandafter\apptocmd\csname\string\algorithmic\endcsname{\alg@body}{}%
  {\renewcommand{\algstyle}{\algsize\setboolean{ALC@noend}{true}\let\algorithmiccomment\algnote}}
\newcommand{\FUNC}[2][]{\STATE\algorithmicfunction\ #2%
  \if\relax\detokenize{#1}\relax\else\algorithmiccomment{#1}\fi\begin{ALC@g}}
\newcommand{\ENDFUNC}{\end{ALC@g}\ifthenelse{\boolean{ALC@noend}}{}%
  {\STATE\algorithmicend\ \algorithmicfunction}}
\newcommand{\alg@pending}{}
\newlength{\alg@indent}
\newcommand{\alg@bar}[2]{\leavevmode\makebox[0pt][l]{%
  \setlength{\alg@indent}{\ALC@tlm}\addtolength{\alg@indent}{-\labelsep}%
  \hspace*{-\alg@indent}\smash{\color{#1}\rule[\dimexpr-#2\baselineskip+0.7\baselineskip\relax]%
    {\dimexpr\linewidth+\alg@indent\relax}{#2\baselineskip}}}}
\newcommand{\alg@shade}[2]{\if@inlabel\alg@bar{#1}{#2}%
  \else\gdef\alg@pending{\alg@bar{#1}{#2}}\fi}
\newcommand{\alg@take}{\alg@pending\gdef\alg@pending{}}
\pretocmd{\algorithmicif}{\alg@take}{}{}
\pretocmd{\algorithmicelse}{\alg@take}{}{}
\pretocmd{\algorithmicfor}{\alg@take}{}{}
\pretocmd{\algorithmicforall}{\alg@take}{}{}
\pretocmd{\algorithmicwhile}{\alg@take}{}{}
\pretocmd{\algorithmicfunction}{\alg@take}{}{}
\newcommand{\Spec}[1][1]{\alg@shade{specbg}{#1}}
\newcommand{\Corr}[1][1]{\alg@shade{corrbg}{#1}}
\makeatother
\newcommand{\shadeword}[2]{{\setlength{\fboxsep}{1pt}\colorbox{#1}{#2}}}

\mlsystitlerunning{Breaking the Dependency Wall: Scaling Agent Swarms via Speculative Execution}

\usepackage{pgfplots}
\pgfplotsset{compat=1.18}
\usepgfplotslibrary{groupplots}
\usetikzlibrary{patterns}
\newcommand{\hatchlines}[2]{%
  \pgfpointanchor{path picture bounding box}{south west}\pgfgetlastxy{\hatchx}{\hatchy}%
  \pgfpointanchor{path picture bounding box}{north east}\pgfgetlastxy{\hatchX}{\hatchY}%
  \pgfmathsetmacro{\hatchh}{\hatchY-\hatchy}%
  \pgfmathtruncatemacro{\hatchn}{ceil((\hatchX-\hatchx+\hatchh)/3)}%
  \pgfscope
  \pgfsetstrokecolor{#1}\pgfsetlinewidth{0.4pt}\pgfsetdash{}{0pt}%
  \foreach \hatchk in {0,...,\hatchn}{%
    \pgfmathsetmacro{\hatchu}{\hatchx-\hatchh+3*\hatchk}%
    \pgfpathmoveto{\pgfpoint{\hatchu pt}{\hatchy}}%
    \pgfpathlineto{\pgfpoint{\hatchu pt+\hatchh pt}{\hatchY}}%
    \ifnum#2=1
      \pgfmathsetmacro{\hatchv}{\hatchx+3*\hatchk}%
      \pgfpathmoveto{\pgfpoint{\hatchv pt}{\hatchy}}%
      \pgfpathlineto{\pgfpoint{\hatchv pt-\hatchh pt}{\hatchY}}%
    \fi
  }%
  \pgfusepath{stroke}%
  \endpgfscope}
\tikzset{
  hatch/.style={path picture={\hatchlines{#1}{0}}},       
  cross hatch/.style={path picture={\hatchlines{#1}{1}}}, 
}

\begin{document}

\twocolumn[
\mlsystitle{Breaking the Dependency Wall: Scaling Agent Swarms\\ via Speculative Execution}



\mlsyssetsymbol{equal}{*}
\mlsyssetsymbol{adv}{\S}

\begin{mlsysauthorlist}
\mlsysauthor{Yuzhen Mao}{su}
\mlsysauthor{Jerry Gu}{su}
\mlsysauthor{Justin Oh}{su}
\mlsysauthor{Kyle Tianshi}{su}
\mlsysauthor{Genghan Zhang}{su}
\mlsysauthor{Qizheng Zhang}{su}
\\
\mlsysauthor{Azalia Mirhoseini}{su,adv}
\mlsysauthor{Christos Kozyrakis}{su,nv,adv}
\end{mlsysauthorlist}

\mlsysaffiliation{su}{Stanford University}
\mlsysaffiliation{nv}{NVIDIA}

\mlsyscorrespondingauthor{Yuzhen Mao}{yuzhenm@stanford.edu}

\mlsyskeywords{Machine Learning, MLSys}

\vskip 0.3in

\begin{abstract}
Agent swarms are expected to accelerate long-horizon tasks by running subtasks in parallel, but adding agents often brings little speedup. While prior work attributes this bottleneck to coordination overhead, the deeper limit lies in task dependencies: downstream agents stall waiting for finalized upstream outputs. Once independent work runs out, extra agents sit idle, fundamentally constraining speedup.
We formalize this constraint as the \emph{dependency wall}. To overcome it, we introduce \toolName, a decentralized agent swarm that speculative-executes on peers' unfinished drafts.
When an upstream draft is updated, \toolName propagates targeted deltas to downstream agents, allowing them to merge changes incrementally rather than rolling back work. 
We evaluate \toolName with Claude Code (Opus~5.5) on science, coding, and mathematics tasks. With four agents, it is 2.34$\times$, 1.75$\times$, and 2.50$\times$ faster than a single agent on Terminal-Bench Science, DeepSWE, and Lean proofs, and 29\%, 10\%, and 16\% faster than DeLM, while matching or exceeding the accuracy of every baseline. These performance gains generalize to Codex with GPT-6-Astra, yielding a 1.62$\times$ speedup at four agents.
\end{abstract}
]



\printAffiliationsAndNotice{\textsuperscript{\S}Equal senior authorship. } 

\section{Introduction}
\label{sec:intro}
Large language model (LLM) agents now take on long-horizon tasks such as repairing large repositories, proving mathematical theorems and completing multi-step terminal jobs, and a single task can take an agent up to hours or days. 
\textbf{Agent swarms} are expected to reduce this latency the same way parallel computing does: split the task into subtasks and run them on several agents~\citep{hadfield2025multiagent,moonshot2026kimi,carlini2026compiler,lin2026scaling}. 
An agent swarm is a multi-agent system with no predefined roles or workflow: how the task is split, and which subtask depends on which, is decided while the task runs (\S\ref{sec:swarms}).
Splitting also keeps each agent's context short, which helps accuracy, since models perform worse as their context grows~\citep{liu2024lost,hsieh2024ruler,du2025contextlength}.  
These benefits make it appealing to run more agents on each task, and recent systems already scale to many agents~\citep{moonshot2026kimi,carlini2026compiler,lin2026scaling}.

\begin{figure}[t]
\centering
\definecolor{cDelm}{HTML}{D55181}\definecolor{cSpec}{HTML}{2A78D6}\definecolor{cCoral}{HTML}{C98500}
\begin{tikzpicture}
\begin{axis}[scale only axis, width=4.0cm, height=2.9cm, xmode=log, log basis x=2, xmin=0.85, xmax=11,
  xtick={1,2,4,8}, xticklabels={1,2,4,8}, ymin=0.9, ymax=3.0, ytick={1,1.5,2,2.5,3},
  yticklabels={1$\times$,1.5$\times$,2$\times$,2.5$\times$,3$\times$}, xlabel={Number of agents}, ylabel={Speedup},
  axis x line*=bottom, axis y line*=left, ymajorgrids, grid style={black!10},
  tick label style={font=\scriptsize}, label style={font=\footnotesize},
  legend style={font=\scriptsize, draw=none, fill=none, at={(1.04,0.5)}, anchor=west, cells={anchor=west}, row sep=1pt},
  clip=false]
\fill[cDelm!12] (axis cs:0.85,1.66) rectangle (axis cs:11,1.78);
\path[hatch=cDelm!60] (axis cs:0.85,1.66) rectangle (axis cs:11,1.78);
\addplot[color=cCoral, line width=1.1pt, mark=triangle*, mark size=1.9pt, mark options={solid}] coordinates {(1,1) (2,1.27) (4,1.31) (8,1.32)};
\addlegendentry{CORAL}
\addplot[color=cDelm, line width=1.1pt, mark=square*, mark size=1.3pt] coordinates {(1,1) (2,1.6) (4,1.66) (8,1.68)};
\addlegendentry{DeLM}
\addplot[color=cSpec, line width=1.1pt, mark=*, mark size=1.6pt] coordinates {(1,1) (2,1.75) (4,2.34) (8,2.86)};
\addlegendentry{\toolName}
\addplot[forget plot, only marks, mark=*, mark size=1.4pt, color=black!70] coordinates {(1,1)};
\addlegendimage{area legend, draw=none, fill=cDelm!12, hatch=cDelm!60}
\addlegendentry{Dependency wall}
\node[font=\scriptsize, text=cSpec, anchor=south east, inner sep=1.5pt] at (axis cs:4,2.34) {2.34$\times$};
\node[font=\scriptsize, text=cSpec, anchor=west, inner sep=1pt] at (axis cs:8.6,2.86) {2.86$\times$};
\node[font=\scriptsize, text=cDelm, anchor=north, inner sep=1.5pt] at (axis cs:8,1.65) {1.68$\times$};
\end{axis}
\end{tikzpicture}
\caption{\textbf{The dependency wall on Terminal-Bench Science.} Speedup over a single agent (Table~\ref{tab:main}). Without speculation, DeLM and CORAL barely gain from two to eight agents.}
\label{fig:wall-tbs}
\end{figure}
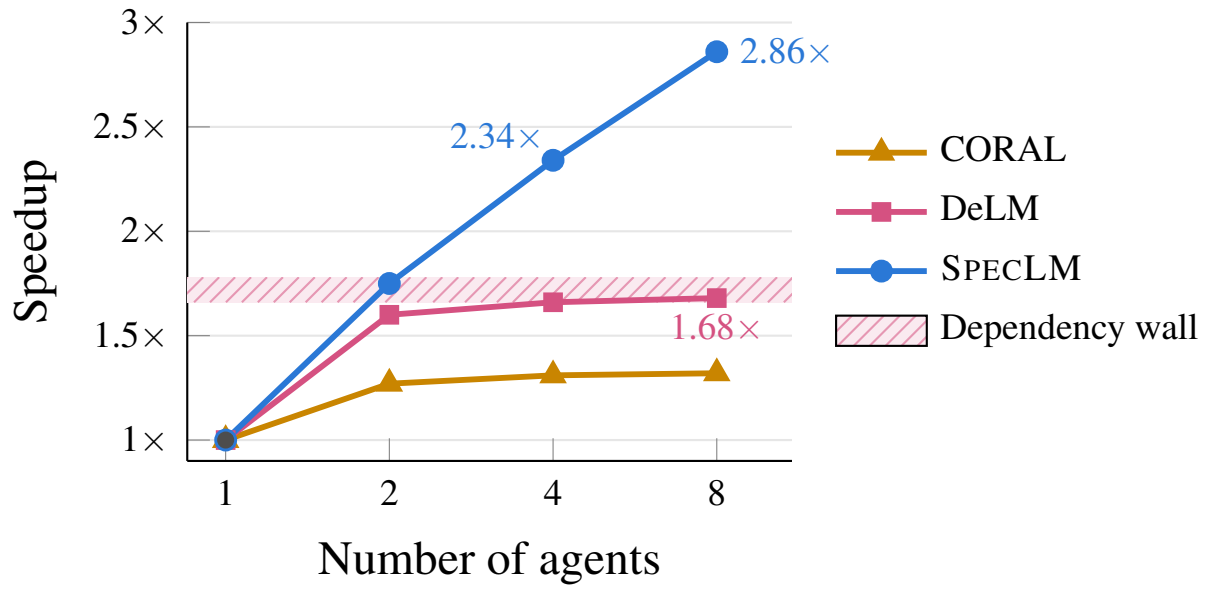

In practice, \textbf{naively scaling up agent swarms brings diminishing returns}~\citep{kim2025scaling,yuan2026moreisless}. 
Prior work attributes this mainly to coordination overhead: an orchestrating agent becomes a bottleneck as it plans the task, dispatches subtasks, and relays results~\citep{hadfield2025multiagent,kim2025scaling}.
Decentralized agent swarms such as DeLM~\citep{mao2026delm} and CORAL~\citep{qu2026coral} reduce this overhead by replacing the orchestrator with a shared context that all agents can read and update. 
However, these gains quickly diminish as the number of agents grows. 
On Terminal-Bench Science (Figure~\ref{fig:wall-tbs}), going from two to eight agents raises DeLM's speedup only from 1.60$\times$ to 1.68$\times$, and CORAL's from 1.27$\times$ to 1.32$\times$.

\suppressfloats[t]

Reducing coordination overhead, therefore, is not enough. We find that the remaining bottleneck lies in the dependencies between subtasks: a downstream agent (the \emph{consumer}) builds on the code, files, or intermediate outputs of an upstream agent (the \emph{producer}). 
More agents finish the independent subtasks sooner, but the dependent subtasks still run one after another. This is a well-understood limit in parallel systems: speedup is bounded by the amount of parallel work and by the longest chain of dependent work~\citep{brent1974parallel}. 
In current agent swarms, this chain is long because each consumer starts only after its producer is completely done. 
We call this limit the \textbf{dependency wall}.

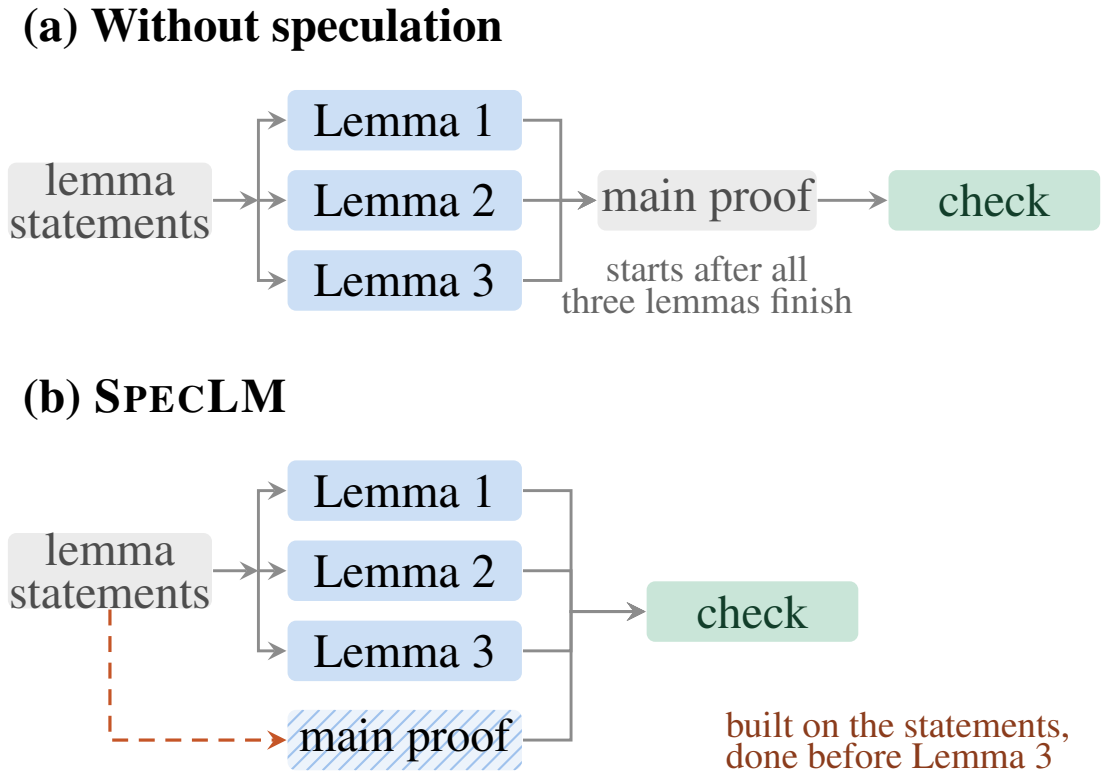
\begin{figure}[t]
\centering
\definecolor{ovDep}{HTML}{2A78D6}\definecolor{ovFix}{HTML}{E8642E}\definecolor{ovVal}{HTML}{2E9A68}
\begin{tikzpicture}[x=1cm, y=1cm, font=\footnotesize,
  nd/.style={rounded corners=1.6pt, inner sep=0pt, minimum height=0.40cm, align=center},
  lem/.style={nd, fill=ovDep!24, minimum width=1.55cm},
  oth/.style={nd, fill=black!8, text=black!70},
  spec/.style={nd, fill=ovDep!9, minimum width=1.55cm, hatch=ovDep!45},
  chk/.style={nd, fill=ovVal!26, text=ovVal!40!black, minimum width=1.4cm},
  ttl/.style={anchor=west, font=\footnotesize\bfseries},
  ann/.style={font=\scriptsize, text=black!60},
  ar/.style={->, >=stealth, line width=0.55pt, draw=black!45},
  sar/.style={->, >=stealth, line width=0.6pt, draw=ovFix!85!black, densely dashed}]
\node[ttl] at (-0.2,0.45) {(a) Without speculation};
\node[oth, minimum width=1.35cm] (aI) at (0.5,-0.68) {lemma\\[-2pt]statements};
\node[lem] (aH) at (2.45,-0.15) {Lemma 1};
\node[lem] (aC) at (2.45,-0.68) {Lemma 2};
\node[lem] (aU) at (2.45,-1.21) {Lemma 3};
\node[oth, minimum width=1.45cm] (aM) at (4.45,-0.68) {main proof};
\node[chk] (aK) at (6.35,-0.68) {check};
\draw[ar] (aI.east) -- ++(0.3,0) coordinate (af);
\foreach \n in {aH,aC,aU} \draw[ar] (af) |- (\n.west);
\foreach \n in {aH,aC,aU} \draw[ar] (\n.east) -- ++(0.25,0) |- (aM.west);
\draw[ar] (aM) -- (aK);
\node[ann, align=center, anchor=north] at (4.45,-0.92) {starts after all\\[-2pt]three lemmas finish};
\begin{scope}[yshift=-2.45cm]
\node[ttl] at (-0.2,0.45) {(b) \toolName};
\node[oth, minimum width=1.35cm] (I) at (0.5,-0.68) {lemma\\[-2pt]statements};
\node[lem] (H) at (2.45,-0.15) {Lemma 1};
\node[lem] (C) at (2.45,-0.68) {Lemma 2};
\node[lem] (U) at (2.45,-1.21) {Lemma 3};
\node[spec] (M) at (2.45,-1.80) {main proof};
\node[chk] (K) at (4.75,-0.95) {check};
\draw[ar] (I.east) -- ++(0.3,0) coordinate (f);
\foreach \n in {H,C,U} \draw[ar] (f) |- (\n.west);
\draw[sar] (I.south) |- (M.west);
\foreach \n in {H,C,U,M} \draw[ar] (\n.east) -- (3.55,0 |- \n.east) |- (K.west);
\node[ann, text=ovFix!60!black, anchor=west, align=left] at (4.45,-1.8) {built on the statements,\\[-2pt]done before Lemma 3};
\end{scope}
\end{tikzpicture}
\caption{\textbf{A subtask DAG under $L_{\mathrm{wait}}$ and $L_{\mathrm{spec}}$} (Lean proof, Erd\H{o}s \#650). The main proof builds on three lemmas. \textbf{(a)} Without speculation, it starts only after all three lemmas are proved. \textbf{(b)} In an observed \toolName run with four agents, one agent writes the main proof against the lemma statements while the lemmas are still being proved, and finishes it before the last lemma is done. Once the lemmas are proved, the main proof is used as is, without any edits to its body.}
\label{fig:dag}
\end{figure}

Breaking the wall requires shortening this chain: a consumer must start before its inputs are final, that is, it must \emph{speculate}.
Speculation is a long-standing technique in computer systems.
Processors predict values and run dependent instructions early~\citep{lipasti1996dataflow}, and thread-level speculation and speculative file systems run consumers ahead of their producers~\citep{sohi1995multiscalar,steffan1998tls,nightingale2005speculator}.
In agent swarms, a consumer does not need to predict a producer's output because it can build directly on the producer's published draft. 
The part it needs, such as an interface or a lemma statement, is often ready before the producer finishes and already close to its final form. 
In one Lean run (Figure~\ref{fig:dag}), for example, the main proof of Erd\H{o}s~\#650 depends on three lemmas. 
One agent treats the lemma statements as proved and writes the main proof against them while its peers are still proving the lemmas. 
It finishes before the last lemma is proved, and the main proof needs no edits once the lemmas are done. 

Speculating on a peer's draft, however, raises two challenges. 
\textbf{Challenge \#1: When to speculate.} Speculating too early builds on work that is about to change; speculating too late wastes time when a draft is already usable. Neither agent can make this call alone: only the producer knows when its unfinished work is stable enough to build on, and only the consumer knows which parts it needs and whether starting early will pay off. Existing schedulers for LLM workflows cannot decide for them: they run only tasks whose inputs are final~\citep{kim2024llmcompiler,luo2025autellix}, and they cannot see how usable a draft is. 
\textbf{Challenge \#2: Correcting wrong speculation.} While a consumer builds on a draft, its producer may keep revising it. Existing speculation discards and redoes work whenever its input changes~\citep{jefferson1985virtualtime,ye2025specactions,yu2026tomasullm}. For a long-running consumer agent, however, a small upstream change may require only a local correction, yet rollback would discard the valid work as well. This risk is substantial: in our Terminal-Bench Science runs, 38\% of the cost goes to work built on drafts that later change. The challenge is therefore to identify and revise the affected parts while preserving the rest, even when consumers have edited the same files.

\begin{figure}[t]
\centering
\definecolor{ovDep}{HTML}{2A78D6}\definecolor{ovWait}{HTML}{D99A00}
\definecolor{ovFix}{HTML}{E8642E}\definecolor{ovVal}{HTML}{2E9A68}
\begin{tikzpicture}[x=0.68cm, y=0.50cm, font=\footnotesize,
  seg/.style={draw=white, line width=0.7pt, rounded corners=1.4pt, inner sep=0pt, minimum height=0.38cm, anchor=west},
  dep/.style={seg, fill=ovDep!24},
  oth/.style={seg, fill=black!8, text=black!65},
  wait/.style={seg, fill=ovWait!22, text=ovWait!45!black},
  spec/.style={seg, fill=ovDep!9, hatch=ovDep!45},
  fix/.style={seg, fill=ovFix!28, text=ovFix!40!black},
  val/.style={seg, fill=ovVal!26, text=ovVal!40!black},
  lbl/.style={anchor=east, font=\footnotesize, text=black!70},
  ttl/.style={anchor=west, font=\footnotesize\bfseries},
  ann/.style={font=\scriptsize, text=black!60},
  guide/.style={draw=black!40, densely dashed, line width=0.45pt}]
\newcommand{\ovseg}[5]{\node[#4, minimum width=#3cm*0.68-#2cm*0.68] at (#2,#1) {#5};}
\node[ttl] at (-0.95,1.6) {(a) Without speculation (e.g., DeLM)};
\foreach \r/\n in {0/A1,-1/A2,-2/A3,-3/A4} \node[lbl] at (-0.1,\r) {\n};
\ovseg{0}{0}{5.0}{dep}{}\node at (3.55,0) {produce $r$};
\ovseg{-1}{0}{2.0}{oth}{own task}
\ovseg{-1}{2.0}{5.0}{wait}{wait for $r$}
\ovseg{-1}{5.0}{8.3}{dep}{$B(r)$}
\ovseg{-1}{8.3}{9.1}{val}{V}
\ovseg{-2}{0}{2.8}{oth}{own task}
\ovseg{-2}{2.8}{5.0}{wait}{wait for $r$}
\ovseg{-2}{5.0}{7.7}{dep}{$C(r)$}
\ovseg{-2}{7.7}{8.5}{val}{V}
\ovseg{-3}{0}{5.8}{oth}{independent task}
\draw[guide] (5.0,0.62)--(5.0,-2.55);
\node[ann, anchor=south] at (5.0,0.55) {$r$ final};
\draw[black!70, line width=0.6pt] (9.1,0.62)--(9.1,-2.55);
\node[ann, anchor=south, text=black!80] at (9.1,0.55) {done};
\begin{scope}[yshift=-3.15cm]
\node[ttl] at (-0.95,1.6) {(b) \toolName};
\foreach \r/\n in {0/A1,-1/A2,-2/A3,-3/A4} \node[lbl] at (-0.1,\r) {\n};
\fill[ovVal!8] (6.45,-0.62) rectangle (9.1,-2.38);
\node[ann, text=ovVal!45!black, align=center, font=\scriptsize\itshape] at (7.78,-1.5) {time saved};
\draw[black!30, densely dashed, line width=0.45pt] (9.1,0.62)--(9.1,-2.55);
\ovseg{0}{0}{5.0}{dep}{}\node at (3.55,0) {produce $r$};
\ovseg{-1}{0}{2.0}{oth}{own task}
\ovseg{-1}{2.0}{2.2}{wait}{}
\ovseg{-1}{2.2}{2.7}{fix}{S}
\ovseg{-1}{2.7}{5.0}{spec}{$B(\hat r)$}
\ovseg{-1}{5.0}{5.6}{fix}{R}
\ovseg{-1}{5.6}{6.4}{val}{V}
\ovseg{-2}{0}{2.8}{oth}{own task}
\ovseg{-2}{2.8}{3.3}{fix}{S}
\ovseg{-2}{3.3}{5.0}{spec}{$C(\hat r)$}
\ovseg{-2}{5.0}{5.55}{fix}{R}
\ovseg{-2}{5.55}{6.35}{val}{V}
\ovseg{-3}{0}{5.8}{oth}{independent task}
\draw[guide, draw=ovFix!80!black] (2.2,0.62)--(2.2,-1.38);
\fill[ovFix] (2.2,0) circle (1.5pt);
\node[ann, anchor=south, text=ovFix!60!black] at (2.2,0.55) {draft $\hat r$};
\draw[guide] (5.0,0.62)--(5.0,-2.55);
\node[ann, anchor=south] at (5.0,0.55) {$r$ final};
\draw[black!70, line width=0.6pt] (6.45,0.62)--(6.45,-2.55);
\node[ann, anchor=south, text=black!80] at (6.45,0.55) {done};
\draw[->, black!50, line width=0.45pt] (0,-3.75)--(9.4,-3.75) node[anchor=west, ann] {time};
\end{scope}
\begin{scope}[yshift=-5.45cm, every node/.style={font=\scriptsize, text=black!75, text height=1.5ex, text depth=0.3ex}]
\newcommand{\ovkey}[4]{\node[#3, minimum width=0.34cm, minimum height=0.24cm, text height=0pt, text depth=0pt, anchor=west] at (#1,#2) {};\node[anchor=west] at (#1+0.55,#2) {#4};}
\ovkey{0}{0}{dep}{dependency chain}
\ovkey{3.8}{0}{oth}{other work}
\ovkey{8.2}{0}{wait}{waiting}
\ovkey{0}{-0.7}{spec}{speculative work}
\ovkey{3.8}{-0.7}{fix}{S: speculate, R: revise}
\ovkey{8.2}{-0.7}{val}{V: validate}
\end{scope}
\end{tikzpicture}
\caption{\textbf{Execution with and without speculation.} \textbf{(a)} A2 and A3 need A1's result $r$. Once their own tasks finish, they wait for $r$ and cannot start $B(r)$ and $C(r)$ until it is final. \textbf{(b)} With \toolName, A1 publishes a draft $\rhat$ while it keeps working. A2 waits only briefly for it and starts speculating on it (S) with $B(\rhat)$, and A3 starts $C(\rhat)$ on the same draft once its own task is done. When $r$ is final, each consumer receives only the difference, revises what changed (R) and validates (V), and both finish earlier with the same four agents. A4's independent work is unaffected.}
\label{fig:overview}
\end{figure}
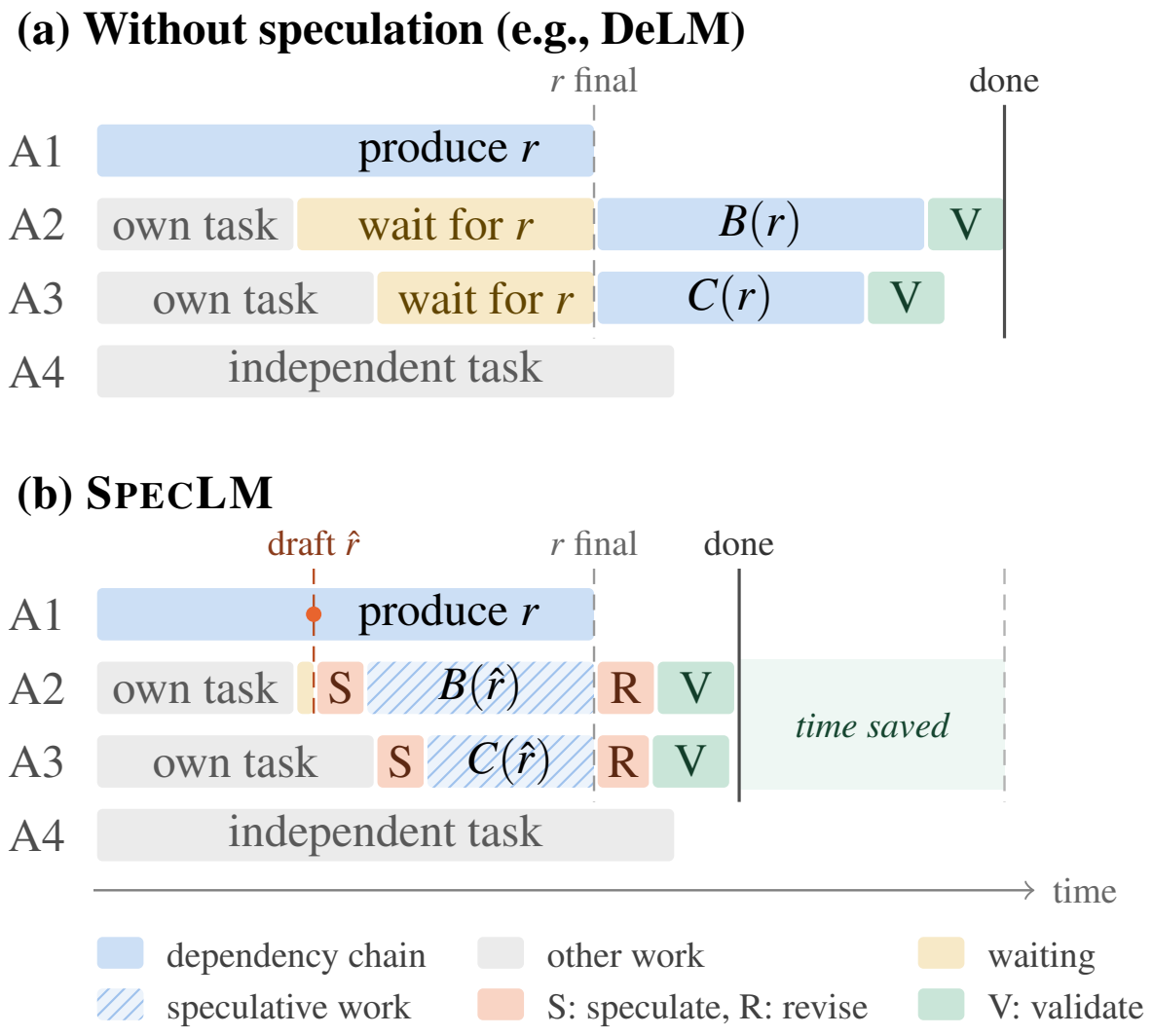

We present \toolName, a decentralized agent swarm that \emph{breaks the dependency wall} by letting agents speculate on their peers' unfinished drafts (Figure~\ref{fig:overview}). 
To our knowledge, it is the first agent swarm in which agents build on each other's unfinished work. 
\toolName addresses the two challenges with two techniques. \emph{Draft-based speculation} (\S\ref{sec:drafts}, Algorithm~\ref{alg:speculative}) splits the decision of when to speculate between the two agents: a producer publishes its work as soon as a peer can build on it, and an idle consumer starts dependent work on that draft only when it expects this to shorten the run. 
\emph{Rollback-free revision} (\S\ref{sec:correction}, Algorithm~\ref{alg:correction}) corrects speculative work without discarding it: when a draft changes, only the consumers that hold it receive the change, and each merges it into its own workspaces.

We evaluate \toolName on long-horizon tasks in science (Terminal-Bench Science~\citep{tbscience2026}), coding (DeepSWE~\citep{huang2026deepswe}), and mathematics (Lean proofs~\citep{erdoslean2026}). 
With four agents, \toolName is 1.75--2.50$\times$ faster than a single agent and 10--29\% faster than DeLM, at similar accuracy and lower cost per task; with eight agents on Terminal-Bench Science, it reaches 2.86$\times$. 
Correction is also cheap: revising work after a draft changes takes only 6.6\% of the cost, whereas discarding it would waste up to 38\%.

In summary, this paper makes the following contributions:
\begin{itemize}
  \item We identify and formalize \emph{the dependency wall}, showing across three domains that once coordination is decentralized, agent swarms stop scaling because       
  consumers wait on in-progress upstream work (\S\ref{sec:motivation}).            
  \item We introduce \emph{draft-based speculation} in \toolName, where producers publish
  usable intermediate drafts and an adaptive gate starts idle consumers only on drafts     
  expected to shorten the critical path (\S\ref{sec:drafts}).
  \item We introduce \emph{rollback-free revision}, which tracks file versions per agent 
  and merges upstream diffs incrementally so revision cost scales with the size of the change rather than the work built on the draft (\S\ref{sec:correction}). 
\end{itemize}

\section{Background and Motivation}
\label{sec:motivation}

\subsection{Agent swarms}
\label{sec:swarms}

An agent swarm is a type of multi-agent system in which multiple agents work concurrently on a shared task. 
Unlike role-based pipelines~\citep{hong2024metagpt,qian2024chatdev} or executors that plan a dependency graph before running it~\citep{kim2024llmcompiler,qin2025flashsearcher}, a swarm has no predefined roles or workflow. 
How the task is split into subtasks, and which subtask depends on which, is decided while the task runs.
Centralized agent swarms route coordination through a main agent (the orchestrator) that plans the task, dispatches subtasks, and relays results~\citep{hadfield2025multiagent,moonshot2026kimi}. 
Workers then wait both at the orchestrator’s synchronization points and for it to pass along their peers’ results.
Decentralized agent swarms remove the orchestrator. 
Agents instead coordinate through a shared context that all of them read and write~\citep{mao2026delm,qu2026coral}. 
In CORAL~\citep{qu2026coral}, agents exploring an open-ended problem share attempts, notes, and skills through a persistent memory. 
In DeLM~\citep{mao2026delm}, agents dividing a task claim subtasks from a common queue, post findings, failures, and completed subtasks to a shared board, and import one another's files.
Each agent's context holds only its own subtasks and what it reads from the shared context, not the whole task, so contexts stay short.


Removing the orchestrator, however, does not remove the dependencies between subtasks. 
DeLM~\citep{mao2026delm} shares intermediate results on its board, but only once they are complete and checked, so that peers can reuse them instead of redoing the work. 
An idle agent can also claim a subtask from the queue, but only if no peer has started it, as in work-stealing schedulers~\citep{blumofe1999workstealing}. 
Neither is speculation. 
Both act only on work that is either final or not yet begun, whereas speculation builds on a result that is in progress and may still change.
A consumer therefore waits for its producer to finish. \S\ref{sec:dependency-wall} shows how this waiting limits speedup.

\subsection{Challenge: The dependency wall}
\label{sec:dependency-wall}

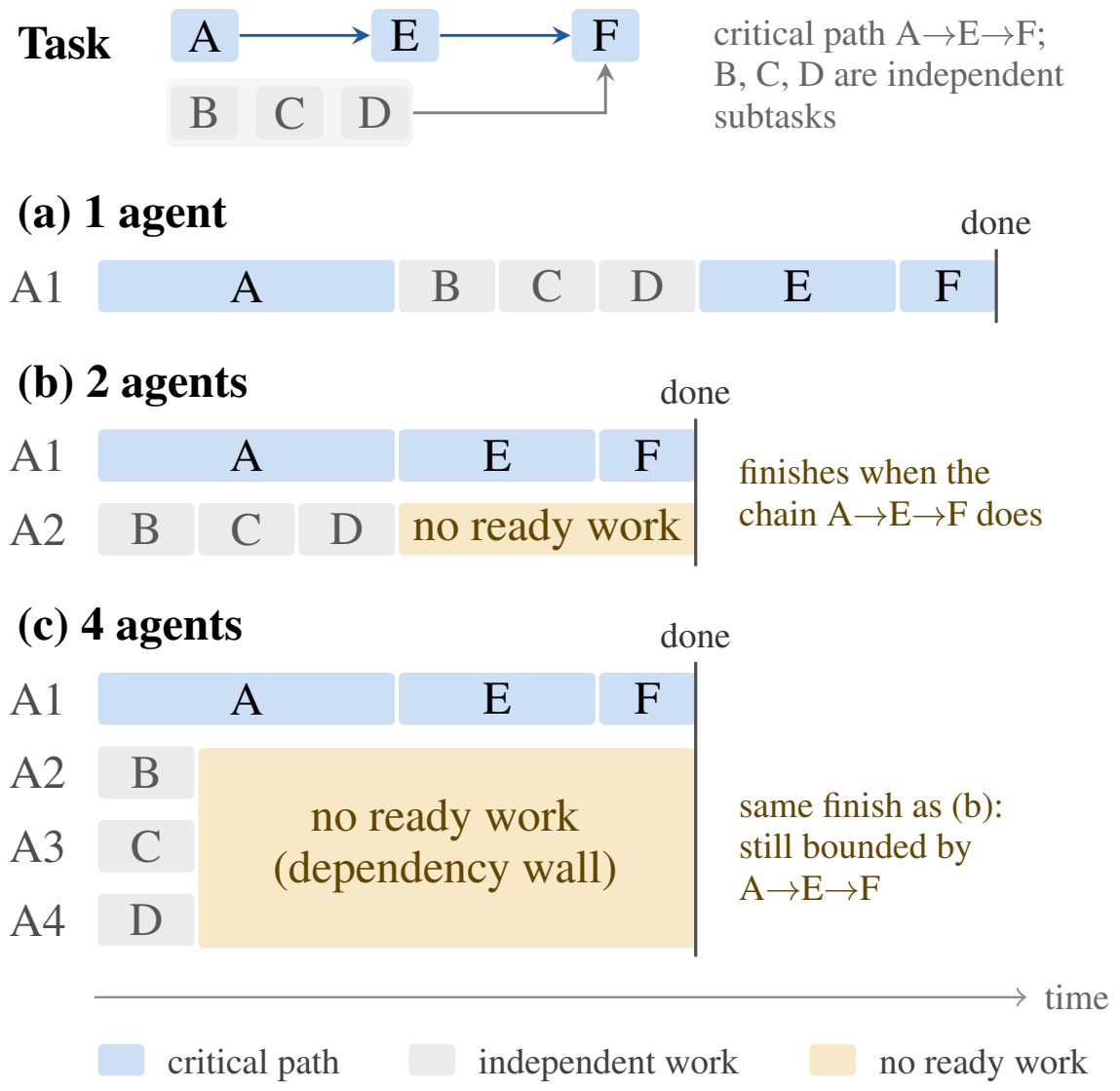
\begin{figure}[t]
\centering
\definecolor{ovDep}{HTML}{2A78D6}\definecolor{ovWait}{HTML}{D99A00}
\begin{tikzpicture}[x=0.68cm, y=0.50cm, font=\footnotesize,
  seg/.style={draw=white, line width=0.7pt, rounded corners=1.4pt, inner sep=0pt, minimum height=0.38cm, anchor=west},
  dep/.style={seg, fill=ovDep!24},
  oth/.style={seg, fill=black!8, text=black!65},
  wait/.style={seg, fill=ovWait!22, text=ovWait!45!black},
  dnode/.style={rounded corners=1.4pt, inner sep=0pt, minimum width=0.46cm, minimum height=0.36cm},
  lbl/.style={anchor=east, font=\footnotesize, text=black!70},
  ttl/.style={anchor=west, font=\footnotesize\bfseries},
  ann/.style={font=\scriptsize, text=black!60},
  note/.style={font=\scriptsize, text=ovWait!45!black, align=left, anchor=west},
  dagarrow/.style={->, >=stealth, line width=0.55pt, draw=black!50}]
\newcommand{\wseg}[5]{\node[#4, minimum width=#3cm*0.68-#2cm*0.68] at (#2,#1) {#5};}
\node[ttl] at (-0.95,0.3) {Task};
\fill[black!4, rounded corners=2pt] (0.72,-1.12) rectangle (3.18,-0.18);
\node[dnode, fill=ovDep!24] (A) at (1.1,0.4) {A};
\node[dnode, fill=ovDep!24] (E) at (3.1,0.4) {E};
\node[dnode, fill=ovDep!24] (F) at (5.1,0.4) {F};
\node[dnode, fill=black!8, text=black!65] (B) at (1.1,-0.65) {B};
\node[dnode, fill=black!8, text=black!65] (C) at (1.95,-0.65) {C};
\node[dnode, fill=black!8, text=black!65] (D) at (2.8,-0.65) {D};
\draw[dagarrow, draw=ovDep!75!black] (A)--(E);
\draw[dagarrow, draw=ovDep!75!black] (E)--(F);
\draw[dagarrow] (3.18,-0.65) -| (F.south);
\node[ann, anchor=west, align=left] at (6.0,-0.12) {critical path A$\to$E$\to$F;\\B, C, D are independent\\subtasks};
\begin{scope}[yshift=-1.5cm]
\node[ttl] at (-0.95,0.95) {(a) 1 agent};
\node[lbl] at (-0.1,0) {A1};
\wseg{0}{0}{3.0}{dep}{A}
\wseg{0}{3.0}{4.0}{oth}{B}
\wseg{0}{4.0}{5.0}{oth}{C}
\wseg{0}{5.0}{6.0}{oth}{D}
\wseg{0}{6.0}{8.0}{dep}{E}
\wseg{0}{8.0}{9.0}{dep}{F}
\draw[black!70, line width=0.6pt] (9.0,0.5)--(9.0,-0.5);
\node[ann, anchor=south, text=black!80] at (9.0,0.45) {done};
\end{scope}
\begin{scope}[yshift=-2.65cm]
\node[ttl] at (-0.95,0.95) {(b) 2 agents};
\foreach \r/\n in {0/A1,-1/A2} \node[lbl] at (-0.1,\r) {\n};
\wseg{0}{0}{3.0}{dep}{A}
\wseg{0}{3.0}{5.0}{dep}{E}
\wseg{0}{5.0}{6.0}{dep}{F}
\wseg{-1}{0}{1.0}{oth}{B}
\wseg{-1}{1.0}{2.0}{oth}{C}
\wseg{-1}{2.0}{3.0}{oth}{D}
\wseg{-1}{3.0}{6.0}{wait}{no ready work}
\draw[black!70, line width=0.6pt] (6.0,0.5)--(6.0,-1.5);
\node[ann, anchor=south, text=black!80] at (6.0,0.45) {done};
\node[note] at (6.25,-0.5) {finishes when the\\chain A$\to$E$\to$F does};
\end{scope}
\begin{scope}[yshift=-4.3cm]
\node[ttl] at (-0.95,0.95) {(c) 4 agents};
\foreach \r/\n in {0/A1,-1/A2,-2/A3,-3/A4} \node[lbl] at (-0.1,\r) {\n};
\wseg{0}{0}{3.0}{dep}{A}
\wseg{0}{3.0}{5.0}{dep}{E}
\wseg{0}{5.0}{6.0}{dep}{F}
\wseg{-1}{0}{1.0}{oth}{B}
\wseg{-2}{0}{1.0}{oth}{C}
\wseg{-3}{0}{1.0}{oth}{D}
\node[draw=white, line width=0.7pt, rounded corners=1.4pt, fill=ovWait!22, minimum width=5*0.68cm, minimum height=2*0.50cm+0.38cm, anchor=north west, inner sep=0pt] at (1.0,-0.62) {};
\node[font=\footnotesize, text=ovWait!45!black, align=center] at (3.5,-2) {no ready work\\(dependency wall)};
\draw[black!70, line width=0.6pt] (6.0,0.5)--(6.0,-3.5);
\node[ann, anchor=south, text=black!80] at (6.0,0.45) {done};
\node[note] at (6.25,-2) {same finish as (b):\\still bounded by\\A$\to$E$\to$F};
\draw[->, black!45, line width=0.45pt] (0,-4.05)--(9.3,-4.05) node[anchor=west, ann] {time};
\end{scope}
\begin{scope}[yshift=-6.75cm, every node/.style={font=\scriptsize, text=black!75, text height=1.5ex, text depth=0.3ex}]
\newcommand{\wkey}[4]{\node[#3, minimum width=0.34cm, minimum height=0.24cm, text height=0pt, text depth=0pt, anchor=west] at (#1,#2) {};\node[anchor=west] at (#1+0.55,#2) {#4};}
\wkey{0}{0}{dep}{critical path}
\wkey{3.1}{0}{oth}{independent work}
\wkey{7.1}{0}{wait}{no ready work}
\end{scope}
\end{tikzpicture}
\caption{\textbf{The dependency wall.} A toy task with fixed work and dependencies: A$\to$E$\to$F is a chain, and B, C and D are independent subtasks whose results F also needs. \textbf{(a)} One agent runs everything in sequence. \textbf{(b)} Two agents finish exactly when the chain does. \textbf{(c)} Four agents finish the independent work sooner, but then have no ready work, and completion is still bounded by A$\to$E$\to$F.}
\label{fig:wall}
\end{figure}

When agents divide a task, its subtasks form a directed acyclic graph (DAG): each subtask is a node, and an edge from $s$ to $s'$ means that $s'$ builds on the result of $s$. For total work $W$ and critical path length $L$, the longest chain of dependent subtasks in the DAG, $n$ agents need at least $\max(W/n, L)$ time~\citep{brent1974parallel}. Efficient coordination brings a system close to this bound, but once $W/n$ falls below $L$, adding agents no longer reduces latency (Figure~\ref{fig:wall}). Shortening $L$ requires starting consumers along the critical path before their producers finish. Consider a chain of dependent subtasks $s_1 \rightarrow s_2 \rightarrow \cdots \rightarrow s_k$ on the critical path. For each $s_i$, let $d_i$ be the time at which its result first becomes usable by $s_{i+1}$ and $f_i \geq d_i$ the time at which it is declared done, both measured from the start of $s_i$. If each consumer starts only when its producer is done, the chain takes
\begin{equation}
L_{\mathrm{wait}} = \sum_{i=1}^{k} f_i,
\end{equation}
however many agents there are and however quickly results are delivered. If each consumer instead starts from its producer's first usable version (Figure~\ref{fig:overview}), the chain takes about
\begin{equation}
L_{\mathrm{spec}} = \sum_{i=1}^{k-1} \left(d_i + c_i\right) + f_k + V,
\end{equation}
as long as each consumer's own work outlasts what remains of its producer's. Here $c_i$ is the time $s_{i+1}$ spends revising its work when later versions of $s_i$'s result arrive, and $V$ is the verification that speculation adds. In the Lean proof of Figure~\ref{fig:dag}, for example, without speculation the main proof starts only when the last lemma is proved ($f_i$); with speculation, it starts from the lemma statements ($d_i$), its revision cost $c_i$ is close to zero because the proof needs no edits, and $V$ is a single final check.

Speculation pays off when $\sum_{i<k} (f_i - d_i)$ is large and $c_i$ and $V$ are small. In agent workloads, a consumer often needs only part of its producer's result that is ready long before the producer finishes, so capturing a large $f_i - d_i$ without building on unstable edits requires deciding when to publish and build on drafts (Challenge~\#1). Moreover, if an upstream update rolls back a consumer's work, $c_i$ grows to all the work done since $d_i$, so keeping $c_i$ small requires rollback-free revision (Challenge~\#2). Finally, $V$ stays small when each agent tests only its own changes during execution and runs a full end-to-end check once at the end (\S\ref{sec:impl}).

\section{Design}
\label{sec:design}

\toolName is a decentralized multi-agent framework in which agents work concurrently in isolated workspaces and coordinate through a shared board. The board maintains a queue of subtasks along with a shared log where agents post intermediate findings, failure reports, and completed subtasks with their associated files. To overcome the dependency wall on top of this shared state, \toolName introduces two mechanisms. First, \emph{draft-based speculation} allows producers to publish usable intermediate drafts so that consumers with no ready work can start dependent subtasks early. Second, \emph{rollback-free revision} tracks file versions across agents and merges upstream draft updates into consumers' ongoing work without rollback.


\subsection{Draft-based speculation}
\label{sec:drafts}

\toolName splits draft-based speculation between the producer, which decides when to expose a draft, and the consumer, which decides when to build on it (Algorithm~\ref{alg:speculative}).


\paragraph{Producer: publishing drafts.} Rather than exposing every intermediate edit, a producer publishes its files to the board as a \emph{draft} (\texttt{on\_progress} in Algorithm~\ref{alg:speculative}) once its work reaches a state that a peer can build on, such as an interface others call, a lemma statement whose proof is still in progress, or a provisional fit of a physical model. Publishing does not block the producer, which continues working on its subtask and publishes updated versions as its work progresses.


\paragraph{Consumer: building on drafts.} When an agent finishes a subtask, it first attempts to claim an open subtask from the queue (line~3 of Algorithm~\ref{alg:speculative}). If no ready subtask is available, rather than waiting for upstream peers to finish, the consumer can speculatively start a dependent subtask using the latest published version of its peers' work, treating unfinished drafts the same as completed results (lines~4--9). As the producer publishes newer versions of the draft, those updates are delivered to the consumer as described in \S\ref{sec:correction}.


\paragraph{Gating speculation.} Speculating whenever an agent is idle is not always beneficial, as building on an unstable draft or duplicating work a peer is already doing adds token cost and revision overhead without shortening the critical path. To filter out unproductive speculation, an idle consumer uses the current board state to assign a confidence score in $[0, 1]$ estimating how likely a candidate subtask is to reduce overall completion time, and starts it only if the score is at least a threshold $\theta$ (line~5 of Algorithm~\ref{alg:speculative}). Otherwise, the agent waits on the board and re-evaluates when peers post new updates (lines~6--7). Lowering $\theta$ makes agents speculate more aggressively, trading higher token cost for lower latency. We set $\theta=0.5$ by default and evaluate this gate in \S\ref{sec:eval-ablation}--\S\ref{sec:eval-threshold}.


\begin{algorithm}[t]
\caption{\toolName{} \shadeword{specbg}{speculation}. An agent claims an open
subtask or, when none is open, speculates the next subtask from peers' latest
drafts. While it works, it publishes its output whenever peers can use it.}
\label{alg:speculative}\label{alg:spec}
\algstyle
\begin{algorithmic}[1]
\FUNC{\algc{worker(a, board)}}
  \WHILE{\textbf{not} \algc{board.all\_done()}}
    \STATE \algc{item = board.claim(a)}
    \IF{\algc{item} is \algc{None}}
      \STATE\Spec \algc{item = speculate(board)} \COMMENT{\algc{None} if score $<\theta$}
      \IF{\algc{item} is \algc{None}}
        \STATE \algc{board.wait()}; \textbf{continue}
      \ENDIF
      \STATE\Spec \algc{board.add(a, item)}
    \ENDIF
    \STATE \algc{a.work\_on(item)} \COMMENT{calls \algc{on\_progress}}
    \STATE \algc{test(item.changes)}
    \STATE \algc{board.done(a, item)}
  \ENDWHILE
  \STATE \algc{submit()}
\ENDFUNC
\Spec\FUNC{\algc{on\_progress(a, board, state)}}
  \Spec\IF{\algc{state.usable\_by\_others()}}
    \STATE\Spec \algc{board.publish(a, state.files)}
  \ENDIF
\ENDFUNC
\end{algorithmic}
\end{algorithm}

\subsection{Rollback-free revision}
\label{sec:correction}

When an upstream draft changes, \toolName updates dependent consumers incrementally by tracking file versions on the board and delivering only the changes to affected agents without rolling back their work (Algorithm~\ref{alg:correction}).


\begin{algorithm}[!h]
\caption{\toolName{} \shadeword{corrbg}{correction}. Publishing a file creates a
new version and queues it for every other agent that holds the file (lines~1--6).
After its next tool call, each holder receives the change as a diff in its
context and merges it into its own copy of the file (lines~7--10).}
\label{alg:correction}\label{alg:reconcile}
\algstyle
\begin{algorithmic}[1]
\FUNC{\algc{board.publish(a, files)}}
  \FOR{\algc{f} in \algc{files}}
    \STATE \algc{v = Version(f,}\newline\hspace*{2em}\algc{parent=board.version[a, f.path])}
    \STATE \algc{board.version[a, f.path] = v}
    \Corr\FOR{\algc{b} in \algc{board.holders(f.path) - \{a\}}}
      \STATE\Corr \algc{board.corrections[b].append(v)}
    \ENDFOR
  \ENDFOR
\ENDFUNC
\FUNC{\algc{on\_new\_version(a, board)}}
  \FOR{\algc{v} in \algc{board.corrections[a].drain()}}
    \STATE \algc{old = board.version[a, v.path]}
    \STATE\Corr \algc{a.context.append(diff(old, v))} \COMMENT{\algc{a} merges it}
  \ENDFOR
\ENDFUNC
\end{algorithmic}
\end{algorithm}

\paragraph{Tracking versions.} Whenever an agent publishes a file, the board creates a new version linked to the parent version the author previously held and records which version of each file every agent holds (lines~1--4). These parent links identify the common ancestor when merging concurrent edits. The board then queues the new version for every other agent holding that file (lines~5--6), so revisions are sent only to the consumers that built on the draft.

\paragraph{Delivering and merging revisions.} Because agents accept input only between tool calls, queued revisions are delivered after the consumer's next tool call as a diff from the version it holds to the new version (lines~7--10). The diff labels each change with its enclosing function so the consumer can tell whether its work is affected without rereading the entire file. When the consumer applies the update, a three-way merge combines the new version with its local copy against their common ancestor. Unmodified files and non-overlapping edits merge automatically, leaving only overlapping edits for the consumer to reconcile. Even if the consumer resolves a conflict by resetting a file to the producer's version, \toolName never rolls back its session, preserving what it learned in its context.

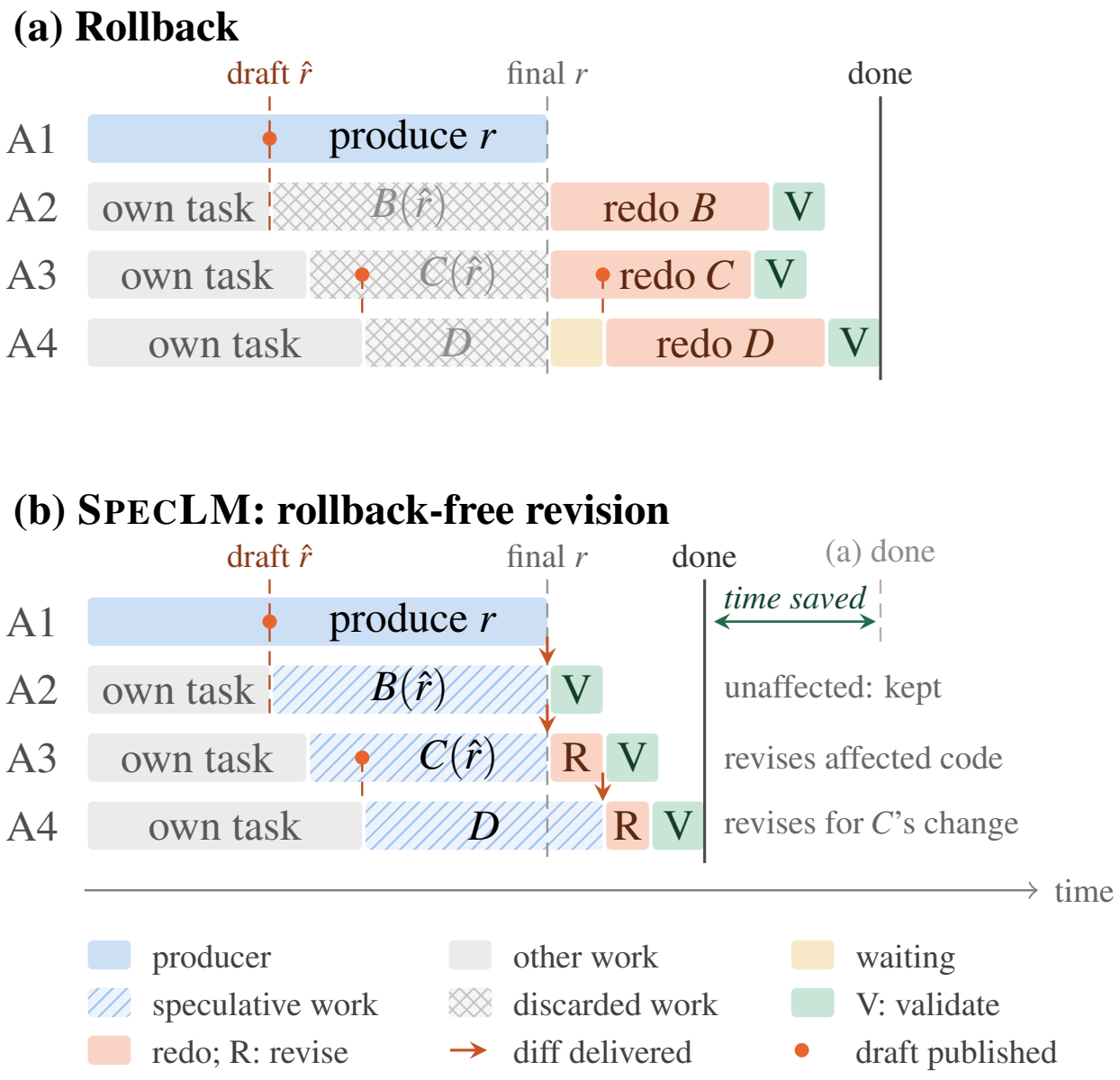
\begin{figure}[t]
\centering
\definecolor{ovDep}{HTML}{2A78D6}\definecolor{ovWait}{HTML}{D99A00}
\definecolor{ovFix}{HTML}{E8642E}\definecolor{ovVal}{HTML}{2E9A68}
\begin{tikzpicture}[x=0.68cm, y=0.50cm, font=\footnotesize,
seg/.style={draw=white, line width=0.7pt, rounded corners=1.4pt, inner sep=0pt, minimum height=0.38cm, anchor=west},
dep/.style={seg, fill=ovDep!24},
oth/.style={seg, fill=black!8, text=black!65},
wait/.style={seg, fill=ovWait!22, text=ovWait!45!black},
spec/.style={seg, fill=ovDep!9, hatch=ovDep!45},
gone/.style={seg, fill=black!4, text=black!45, cross hatch=black!22},
fix/.style={seg, fill=ovFix!28, text=ovFix!40!black},
val/.style={seg, fill=ovVal!26, text=ovVal!40!black},
lbl/.style={anchor=east, font=\footnotesize, text=black!70},
ttl/.style={anchor=west, font=\footnotesize\bfseries},
ann/.style={font=\scriptsize, text=black!60},
note/.style={font=\scriptsize, text=black!60, anchor=west, inner sep=1pt},
guide/.style={draw=black!40, densely dashed, line width=0.45pt},
dlv/.style={->, >=stealth, line width=0.6pt, draw=ovFix!85!black}]
\newcommand{\fseg}[5]{\node[#4, minimum width=#3cm*0.68-#2cm*0.68] at (#2,#1) {#5};}
\node[ttl] at (-0.95,1.6) {(a) Rollback};
\foreach \r/\n in {0/A1,-1/A2,-2/A3,-3/A4} \node[lbl] at (-0.1,\r) {\n};
\fseg{0}{0}{5.0}{dep}{}\node at (3.55,0) {produce $r$};
\fseg{-1}{0}{2.0}{oth}{own task}
\fseg{-1}{2.0}{5.0}{gone}{$B(\hat r)$}
\fseg{-1}{5.0}{7.4}{fix}{redo $B$}
\fseg{-1}{7.4}{8.0}{val}{V}
\fseg{-2}{0}{2.4}{oth}{own task}
\fseg{-2}{2.4}{5.0}{gone}{}\node[text=black!45] at (4.05,-2) {$C(\hat r)$};
\fseg{-2}{5.0}{7.2}{fix}{}\node[text=ovFix!40!black] at (6.4,-2) {redo $C$};
\fseg{-2}{7.2}{7.8}{val}{V}
\fseg{-3}{0}{3.0}{oth}{own task}
\fseg{-3}{3.0}{5.0}{gone}{$D$}
\fseg{-3}{5.0}{5.6}{wait}{}
\fseg{-3}{5.6}{8.0}{fix}{redo $D$}
\fseg{-3}{8.0}{8.6}{val}{V}
\draw[guide, draw=ovFix!80!black] (2.0,0.62)--(2.0,-1.38);
\fill[ovFix] (2.0,0) circle (1.5pt);
\node[ann, anchor=south, text=ovFix!60!black] at (2.0,0.55) {draft $\hat r$};
\draw[guide, draw=ovFix!80!black] (3.0,-2)--(3.0,-2.62);\fill[ovFix] (3.0,-2) circle (1.5pt);
\draw[guide, draw=ovFix!80!black] (5.6,-2)--(5.6,-2.62);\fill[ovFix] (5.6,-2) circle (1.5pt);
\draw[guide] (5.0,0.62)--(5.0,-3.55);
\node[ann, anchor=south] at (5.0,0.55) {final $r$};
\draw[black!70, line width=0.6pt] (8.6,0.62)--(8.6,-3.55);
\node[ann, anchor=south, text=black!80] at (8.6,0.55) {done};
\begin{scope}[yshift=-3.55cm]
\node[ttl] at (-0.95,1.6) {(b) \toolName: rollback-free revision};
\foreach \r/\n in {0/A1,-1/A2,-2/A3,-3/A4} \node[lbl] at (-0.1,\r) {\n};
\fseg{0}{0}{5.0}{dep}{}\node at (3.55,0) {produce $r$};
\fseg{-1}{0}{2.0}{oth}{own task}
\fseg{-1}{2.0}{5.0}{spec}{$B(\hat r)$}
\fseg{-1}{5.0}{5.6}{val}{V}
\fseg{-2}{0}{2.4}{oth}{own task}
\fseg{-2}{2.4}{5.0}{spec}{}\node at (4.05,-2) {$C(\hat r)$};
\fseg{-2}{5.0}{5.6}{fix}{R}
\fseg{-2}{5.6}{6.2}{val}{V}
\fseg{-3}{0}{3.0}{oth}{own task}
\fseg{-3}{3.0}{5.6}{spec}{$D$}
\fseg{-3}{5.6}{6.1}{fix}{R}
\fseg{-3}{6.1}{6.7}{val}{V}
\draw[guide, draw=ovFix!80!black] (2.0,0.62)--(2.0,-1.38);
\fill[ovFix] (2.0,0) circle (1.5pt);
\node[ann, anchor=south, text=ovFix!60!black] at (2.0,0.55) {draft $\hat r$};
\draw[guide] (5.0,0.62)--(5.0,-3.55);
\node[ann, anchor=south] at (5.0,0.55) {final $r$};
\draw[guide, draw=ovFix!80!black] (3.0,-2)--(3.0,-2.62);\fill[ovFix] (3.0,-2) circle (1.5pt);
\draw[dlv] (5.0,-0.22)--(5.0,-0.64);
\draw[dlv] (5.0,-1.22)--(5.0,-1.64);
\draw[dlv] (5.6,-2.22)--(5.6,-2.64);
\draw[black!70, line width=0.6pt] (6.7,0.62)--(6.7,-3.55);
\node[ann, anchor=south, text=black!80] at (6.7,0.55) {done};
\draw[black!30, densely dashed, line width=0.45pt] (8.6,0.62)--(8.6,-0.3);
\node[ann, anchor=south, text=black!45] at (8.6,0.55) {(a) done};
\draw[<->, >=stealth, ovVal!70!black, line width=0.5pt] (6.8,0)--(8.55,0) node[midway, above=-1pt, font=\scriptsize\itshape, text=ovVal!45!black] {time saved};
\node[note] at (6.85,-1) {unaffected: kept};
\node[note] at (6.85,-2) {revises affected code};
\node[note] at (6.85,-3) {revises for $C$'s change};
\draw[->, black!50, line width=0.45pt] (0,-3.95)--(10.3,-3.95) node[anchor=west, ann] {time};
\end{scope}
\begin{scope}[yshift=-6.0cm, every node/.style={font=\scriptsize, text=black!75, text height=1.5ex, text depth=0.3ex}]
\newcommand{\fkey}[4]{\node[#3, minimum width=0.34cm, minimum height=0.24cm, text height=0pt, text depth=0pt, anchor=west] at (#1,#2) {};\node[anchor=west] at (#1+0.55,#2) {#4};}
\fkey{0}{0}{dep}{producer}
\fkey{3.9}{0}{oth}{other work}
\fkey{7.6}{0}{wait}{waiting}
\fkey{0}{-0.7}{spec}{speculative work}
\fkey{3.9}{-0.7}{gone}{discarded work}
\fkey{7.6}{-0.7}{val}{V: validate}
\fkey{0}{-1.4}{fix}{redo; R: revise}
\draw[->, >=stealth, line width=0.6pt, draw=ovFix!85!black] (3.95,-1.4)--(4.35,-1.4);\node[anchor=west] at (4.45,-1.4) {diff delivered};
\fill[ovFix] (7.75,-1.4) circle (1.5pt);\node[anchor=west] at (8.15,-1.4) {draft published};
\end{scope}
\end{tikzpicture}
\caption{\textbf{Keeping work built on a draft.} A2 and A3 build $B$ and $C$ on A1's draft $\hat r$, and A4 builds $D$ on A3's draft of $C$. \textbf{(a)} Rollback keeps work only if its input is unchanged, so all three consumers redo their work after the final versions arrive, including A2. \textbf{(b)} \toolName queues $r$ only for A2 and A3, the agents that hold it (Algorithm~\ref{alg:correction}, lines~5--6), and each receives the diff in its context and merges it into its own copy (line~10). A2's work does not depend on the changed code and is kept; A3 revises the part of $C$ that does (R), and its revision reaches A4 in turn.}
\label{fig:revision}
\end{figure}

Figure~\ref{fig:revision} contrasts this approach with traditional rollback when A2 and A3 build $B$ and $C$ on A1's draft $\hat{r}$, and A4 builds $D$ on A3's draft of $C$. When A1 finishes $r$, rollback discards all work built on the drafts ($B$, $C$, and $D$) and redoes it from scratch. In \toolName, $r$ is delivered as a diff only to A2 and A3. Because A2's work does not depend on the changed code, it is kept as is, while A3 revises only the affected part of $C$ and propagates its update to A4 in turn. The cost of a revision therefore grows with the size of the change rather than with the total work built on the draft.

\subsection{Implementation}
\label{sec:impl}

\toolName uses Claude Code or Codex as its underlying agents. The shared board runs as a Python service backed by SQLite, which stores the subtask queue, shared log, and published file versions. Agents interact with the board through a command-line client using their existing shell tool, while post-tool hooks deliver queued board updates between tool calls, and agent prompts specify the publishing and speculation rules above. To keep verification overhead from growing with the number of agents, each agent tests only its own changes during execution rather than re-testing peers' work, and posts any failure found in a peer's output to the board so it is diagnosed and fixed once. Each agent then runs a full end-to-end check once after all subtasks are complete.
\section{Experiments}
\label{sec:eval}


\begin{table*}[t]
\centering
\caption{\textbf{Main results with Claude Code (Opus~5.5)} on Terminal-Bench Science (11 tasks), DeepSWE (10 tasks) and Lean proofs (6 tasks). $\uparrow$/$\downarrow$: higher/lower is better. Speedup is relative to the single agent on the same benchmark. $\pm$ is the sample SD across three rounds.}
\label{tab:main}
\small
\setlength{\tabcolsep}{7pt}
\renewcommand{\arraystretch}{1.1}
\scalebox{0.9}{%
\begin{tabular}{lcccccc}
\toprule
\textbf{Method} & $\boldsymbol{n}$ & \textbf{Accuracy (\%)}\,$\uparrow$ & \textbf{Latency (min)}\,$\downarrow$ & \textbf{Speedup}\,$\uparrow$ & \textbf{Cost/Task (\$)}\,$\downarrow$ & \textbf{Cost/Sub.\ (\$)}\,$\downarrow$ \\
\midrule
\rowcolor{benchrow}\multicolumn{7}{c}{\textbf{Terminal-Bench Science}~{\footnotesize\color{black!55}(science, 11 tasks)}} \\
Single agent & 1 & 87.88\std{6.94} & 162.55\std{1.16} & 1.00$\times$ & 23.57\std{1.20} & 23.57\std{1.20} \\
\methodsep
& 2 & 81.82\std{9.09} & 149.97\std{21.50} & 1.08$\times$ & 22.96\std{4.20} & 22.96\std{4.20} \\
\multirow{-2}{*}{Native subagents} & 4 & \textbf{93.94}\std{5.25} & 152.99\std{18.49} & 1.06$\times$ & 31.97\std{3.66} & 31.97\std{3.66} \\
\methodsep
& 2 & 90.91\std{0.00} & 127.70\std{13.72} & 1.27$\times$ & 38.07\std{6.67} & 19.04\std{3.34} \\
\multirow{-2}{*}{CORAL} & 4 & \textbf{93.94}\std{5.25} & 124.22\std{11.35} & 1.31$\times$ & 63.87\std{8.51} & 15.97\std{2.13} \\
\methodsep
& 2 & 92.42\std{5.25} & 101.33\std{8.81} & 1.60$\times$ & 26.52\std{2.01} & 13.26\std{1.01} \\
\multirow{-2}{*}{DeLM} & 4 & 91.67\std{1.31} & 98.09\std{5.75} & 1.66$\times$ & 42.11\std{3.34} & 10.53\std{0.84} \\
\methodsep
\oursrow & 2 & 92.42\std{6.94} & 93.01\std{4.16} & 1.75$\times$ & \textbf{22.74}\std{1.53} & 11.37\std{0.76} \\
\oursrow \multirow{-2}{*}{\textbf{\toolName}} & 4 & \textbf{93.94}\std{5.25} & \textbf{69.42}\std{2.91} & \textbf{2.34}$\times$ & 37.24\std{2.09} & \textbf{9.31}\std{0.52} \\
\midrule
\rowcolor{benchrow}\multicolumn{7}{c}{\textbf{DeepSWE v1.1}~{\footnotesize\color{black!55}(coding, 10 tasks)}} \\
Single agent & 1 & 71.67\std{2.89} & 49.58\std{3.11} & 1.00$\times$ & 12.01\std{0.60} & 12.01\std{0.60} \\
\methodsep
& 2 & 86.67\std{15.28} & 48.21\std{7.07} & 1.03$\times$ & 13.98\std{1.89} & 13.98\std{1.89} \\
\multirow{-2}{*}{Native subagents} & 4 & 65.00\std{12.91} & 63.78\std{2.00} & 0.78$\times$ & 21.52\std{1.16} & 21.52\std{1.16} \\
\methodsep
& 2 & 93.33\std{2.89} & 61.57\std{2.15} & 0.81$\times$ & 26.75\std{0.88} & 13.37\std{0.44} \\
\multirow{-2}{*}{CORAL} & 4 & 89.17\std{1.44} & 71.58\std{1.92} & 0.69$\times$ & 58.14\std{1.95} & 14.53\std{0.49} \\
\methodsep
& 2 & 88.33\std{2.89} & 32.98\std{2.47} & 1.50$\times$ & 12.15\std{0.57} & 6.07\std{0.28} \\
\multirow{-2}{*}{DeLM} & 4 & 90.83\std{8.78} & 31.61\std{0.96} & 1.57$\times$ & 24.49\std{0.67} & 6.12\std{0.17} \\
\methodsep
\oursrow & 2 & \textbf{96.67}\std{5.77} & 31.52\std{0.48} & 1.57$\times$ & \textbf{10.80}\std{0.30} & 5.40\std{0.15} \\
\oursrow \multirow{-2}{*}{\textbf{\toolName}} & 4 & 93.33\std{5.77} & \textbf{28.34}\std{2.48} & \textbf{1.75}$\times$ & 18.47\std{0.80} & \textbf{4.62}\std{0.20} \\
\midrule
\rowcolor{benchrow}\multicolumn{7}{c}{\textbf{Lean proofs}~{\footnotesize\color{black!55}(mathematics, 6 tasks)}} \\
Single agent & 1 & 94.44\std{9.62} & 62.92\std{13.61} & 1.00$\times$ & 10.07\std{2.09} & 10.07\std{2.09} \\
\methodsep
& 2 & 100.00\std{0.00} & 32.09\std{2.16} & 1.96$\times$ & \textbf{7.02}\std{0.37} & 7.02\std{0.37} \\
\multirow{-2}{*}{Native subagents} & 4 & 100.00\std{0.00} & 32.35\std{1.72} & 1.94$\times$ & 8.33\std{0.53} & 8.33\std{0.53} \\
\methodsep
& 2 & 100.00\std{0.00} & 65.86\std{6.30} & 0.96$\times$ & 21.22\std{2.51} & 10.61\std{1.26} \\
\multirow{-2}{*}{CORAL} & 4 & 100.00\std{0.00} & 75.61\std{5.09} & 0.83$\times$ & 39.21\std{2.24} & 9.80\std{0.56} \\
\methodsep
& 2 & 100.00\std{0.00} & 31.78\std{2.27} & 1.98$\times$ & 12.26\std{0.61} & 6.13\std{0.31} \\
\multirow{-2}{*}{DeLM} & 4 & 100.00\std{0.00} & 29.93\std{2.04} & 2.10$\times$ & 20.31\std{1.77} & 5.08\std{0.44} \\
\methodsep
\oursrow & 2 & 100.00\std{0.00} & 30.47\std{2.80} & 2.06$\times$ & 10.37\std{0.46} & 5.18\std{0.23} \\
\oursrow \multirow{-2}{*}{\textbf{\toolName}} & 4 & 100.00\std{0.00} & \textbf{25.20}\std{3.20} & \textbf{2.50}$\times$ & 16.62\std{1.90} & \textbf{4.16}\std{0.48} \\
\bottomrule
\end{tabular}%
}
\end{table*}

\begin{table*}[t]
\centering
\caption{\textbf{Results with Codex (GPT-6-Astra)} on Terminal-Bench Science (11 tasks). $\uparrow$/$\downarrow$: higher/lower is better. Speedup is relative to the single agent. $\pm$ is the sample SD across three rounds.}
\label{tab:codex}
\small
\setlength{\tabcolsep}{7pt}
\renewcommand{\arraystretch}{1.1}
\scalebox{0.9}{%
\begin{tabular}{lcccccc}
\toprule
\textbf{Method} & $\boldsymbol{n}$ & \textbf{Accuracy (\%)}\,$\uparrow$ & \textbf{Latency (min)}\,$\downarrow$ & \textbf{Speedup}\,$\uparrow$ & \textbf{Cost/Task (\$)}\,$\downarrow$ & \textbf{Cost/Sub.\ (\$)}\,$\downarrow$ \\
\midrule
\rowcolor{benchrow}\multicolumn{7}{c}{\textbf{Terminal-Bench Science}~{\footnotesize\color{black!55}(science, 11 tasks)}} \\
Single agent & 1 & 81.82\std{9.09} & 52.00\std{10.01} & 1.00$\times$ & \textbf{12.77}\std{3.48} & 12.77\std{3.48} \\
\methodsep
\oursrow & 2 & \textbf{87.88}\std{5.25} & 41.37\std{4.87} & 1.26$\times$ & 23.85\std{1.59} & 11.93\std{0.80} \\
\oursrow \multirow{-2}{*}{\textbf{\toolName}} & 4 & 84.85\std{10.50} & \textbf{32.13}\std{2.63} & \textbf{1.62}$\times$ & 40.93\std{4.23} & \textbf{10.23}\std{1.06} \\
\bottomrule
\end{tabular}%
}
\end{table*}

We evaluate \toolName on long-horizon tasks from three domains: science (Terminal-Bench Science), coding (DeepSWE) and mathematics (Lean proofs). We ask how much faster \toolName finishes than a single agent and than other multi-agent systems with similar accuracy, including with another model and agent harness (\S\ref{sec:eval-main}), and how it scales with the number of agents (\S\ref{sec:eval-scaling}). We then examine what agents speculate on in each domain (\S\ref{sec:speculation-case-studies}), how much each technique contributes (\S\ref{sec:eval-ablation}), how the gate's threshold trades latency for cost (\S\ref{sec:eval-threshold}), how much of the agents' work is speculative and what speculation and correction cost (\S\ref{sec:eval-cost}), and how splitting a task shortens each agent's context (\S\ref{sec:eval-context}).

\paragraph{Benchmarks.}
\toolName targets long-horizon tasks, where agents have time to share progress and split the remaining work; on short tasks, a single agent finishes before coordination can pay off. We therefore select tasks by the latency of a single agent. Of the 70 tasks in Terminal-Bench Science~0.1.0~\citep{tbscience2026}, we use all 11 that require no GPU and take a single Claude Code agent (Opus~5.5) between one and six hours. From DeepSWE~v1.1~\citep{huang2026deepswe} we follow the selection of DeLM~\citep{mao2026delm} and use its 10 long-horizon tasks. For Lean, we build six proof tasks on which a single Claude Code agent takes between 30 minutes and about two hours: four solved problems randomly selected from erdos-lean~\citep{erdoslean2026}, which formalizes problems from the Erd\H{o}s collection~\citep{bloom2026erdos}, and two classical theorems randomly selected from Lean Eval~\citep{leaneval2026}. Appendix~\ref{app:tasks} lists every task with its single-agent latency.

\paragraph{Setup.}
Unless noted, agents run Claude Code~2.1.280 with Claude Opus~5.5 at extra-high reasoning effort, and each configuration runs three times. Table~\ref{tab:codex} uses Codex~0.163.0 with GPT-6-Astra. We compare against a single Claude Code agent; Claude Code or Codex with native subagents, with at most $n$ running at once; CORAL~\citep{qu2026coral}, adapted to tasks with a single final answer; and DeLM~\citep{mao2026delm}. \toolName, DeLM and CORAL give every worker its own task container, whereas native subagents share one. \emph{Accuracy} is the mean pass rate of individual final submissions; \emph{Latency} is the mean over workers of the time from a worker's first model call to its final result, excluding setup and grading. \emph{Cost/Task} is the API cost of a whole team, and \emph{Cost/Sub.} divides it by the number of submissions: $n$ for \toolName, DeLM and CORAL, whose agents each submit their own solution, and one for a single agent and native subagents, where only the main agent submits.

\subsection{Main results}
\label{sec:eval-main}
Table~\ref{tab:main} reports results across all three benchmarks with Claude Code (Opus~5.5). With four agents, \toolName finishes in 69.4, 28.3, and 25.2 minutes on Terminal-Bench Science, DeepSWE, and Lean, achieving 2.34$\times$, 1.75$\times$, and 2.50$\times$ speedups over a single agent. With two agents, it reaches 1.75$\times$ on Terminal-Bench Science at slightly lower cost per task (\$22.74 vs.\ \$23.57) and 2.06$\times$ on Lean. On Lean, every proof submitted by \toolName is accepted, including a Hopf--Rinow run that finishes in 60--79 minutes where the single agent times out after three hours. Across all three benchmarks, \toolName ($n=4$) achieves the lowest cost per submission of any configuration.

Systems that add agents without speculation gain much less. Across Terminal-Bench Science, DeepSWE, and Lean, four \toolName agents finish 29\%, 10\%, and 16\% faster than four DeLM agents at 12\%, 25\%, and 18\% lower cost per task, while also improving accuracy on the first two (93.9\% vs.\ 91.7\% and 93.3\% vs.\ 90.8\%). Native subagents are at most 1.08$\times$ faster than a single agent on Terminal-Bench Science and DeepSWE; on Lean they reach 1.94--1.96$\times$ at lower cost per task, but four \toolName agents still finish 22\% sooner (25.2 vs.\ 32.4 minutes). CORAL, whose agents explore alternatives rather than divide the task, reaches 1.27--1.31$\times$ on Terminal-Bench Science and is slower than a single agent on DeepSWE and Lean at 1.6--4.8$\times$ the single-agent cost.

\toolName also generalizes across harnesses and models: with Codex and GPT-6-Astra on Terminal-Bench Science (Table~\ref{tab:codex}), two and four \toolName agents are 1.26$\times$ and 1.62$\times$ faster than a single agent at higher accuracy (87.9\% and 84.8\% vs.\ 81.8\%).

\subsection{Scaling}
\label{sec:eval-scaling}

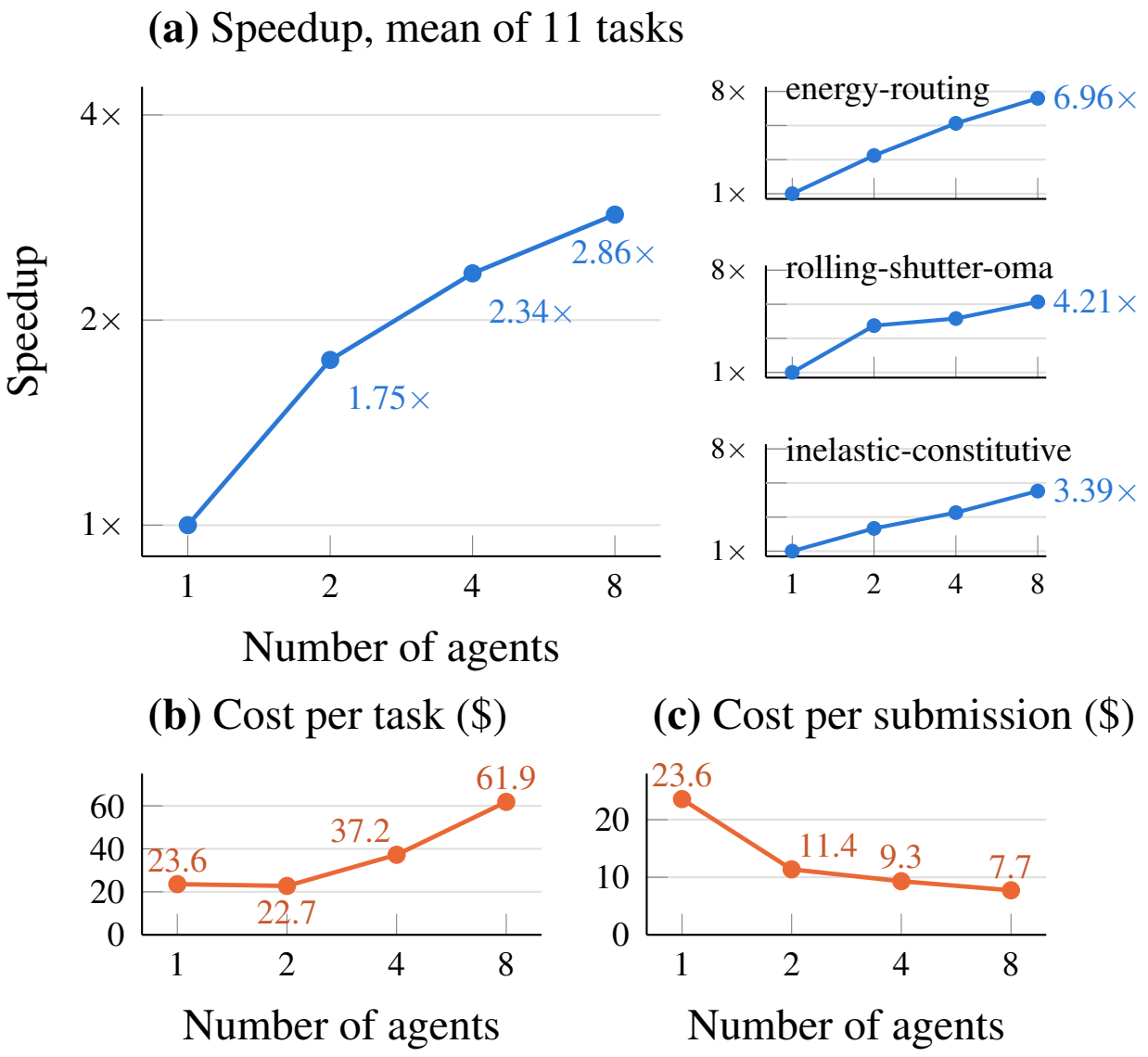
\begin{figure}[t]
\centering
\definecolor{plotblue}{HTML}{2A78D6}\definecolor{plotorange}{HTML}{EB6834}
\begin{tikzpicture}
\pgfplotsset{scbase/.style={scale only axis, xmin=0.8, xtick={1,2,4,8}, xticklabels={1,2,4,8}, axis x line*=bottom, axis y line*=left, ymajorgrids, grid style={black!12}, tick label style={font=\scriptsize}, label style={font=\footnotesize}, title style={font=\footnotesize, anchor=south west, at={(0,1)}, inner sep=1pt}, every axis plot/.append style={line width=0.9pt}, clip=false}}
\begin{axis}[xmode=log, log basis x=2, scbase, xmax=10, ymode=log, log basis y=2, ymin=0.9, ymax=4.4, at={(0,2.70cm)}, anchor=south west, width=3.7cm, height=3.35cm,
  ytick={1,2,4}, yticklabels={1$\times$,2$\times$,4$\times$},
  title={\textbf{(a)} Speedup, mean of 11 tasks}, xlabel={Number of agents}, ylabel={Speedup}]
\addplot[plotblue, mark=*, mark size=1.4pt] coordinates {(1,1.000) (2,1.748) (4,2.342) (8,2.856)};
\node[font=\scriptsize, text=plotblue, anchor=north west, inner sep=1.5pt] at (axis cs:2.080,1.649) {1.75$\times$};
\node[font=\scriptsize, text=plotblue, anchor=north west, inner sep=1.5pt] at (axis cs:4.160,2.209) {2.34$\times$};
\node[font=\scriptsize, text=plotblue, anchor=north, inner sep=1.5pt] at (axis cs:8.000,2.695) {2.86$\times$};
\end{axis}
\begin{axis}[xmode=log, log basis x=2, scbase, xmax=8.6, ymode=log, log basis y=2, ymin=0.9, ymax=8.8, at={(4.45cm,5.25cm)}, anchor=south west, width=2.0cm, height=0.8cm, xticklabels={},
  tick label style={font=\tiny}, ytick={1,8}, yticklabels={1$\times$,8$\times$}, extra y ticks={2,4}, extra y tick labels={},
  title={energy-routing}, title style={font=\scriptsize, at={(0.05,0.958)}, anchor=west}, every axis title shift=0pt]
\addplot[plotblue, mark=*, mark size=1.1pt, line width=0.8pt] coordinates {(1,1.000) (2,2.174) (4,4.183) (8,6.956)};
\node[font=\scriptsize, text=plotblue, anchor=west, inner sep=1pt] at (axis cs:8.7,6.956) {6.96$\times$};
\end{axis}
\begin{axis}[xmode=log, log basis x=2, scbase, xmax=8.6, ymode=log, log basis y=2, ymin=0.9, ymax=8.8, at={(4.45cm,3.975cm)}, anchor=south west, width=2.0cm, height=0.8cm, xticklabels={},
  tick label style={font=\tiny}, ytick={1,8}, yticklabels={1$\times$,8$\times$}, extra y ticks={2,4}, extra y tick labels={},
  title={rolling-shutter-oma}, title style={font=\scriptsize, at={(0.05,0.958)}, anchor=west}, every axis title shift=0pt]
\addplot[plotblue, mark=*, mark size=1.1pt, line width=0.8pt] coordinates {(1,1.000) (2,2.591) (4,2.993) (8,4.205)};
\node[font=\scriptsize, text=plotblue, anchor=west, inner sep=1pt] at (axis cs:8.7,4.205) {4.21$\times$};
\end{axis}
\begin{axis}[xmode=log, log basis x=2, scbase, xmax=8.6, ymode=log, log basis y=2, ymin=0.9, ymax=8.8, at={(4.45cm,2.70cm)}, anchor=south west, width=2.0cm, height=0.8cm,
  tick label style={font=\tiny}, ytick={1,8}, yticklabels={1$\times$,8$\times$}, extra y ticks={2,4}, extra y tick labels={},
  title={inelastic-constitutive}, title style={font=\scriptsize, at={(0.05,0.958)}, anchor=west}, every axis title shift=0pt]
\addplot[plotblue, mark=*, mark size=1.1pt, line width=0.8pt] coordinates {(1,1.000) (2,1.588) (4,2.190) (8,3.394)};
\node[font=\scriptsize, text=plotblue, anchor=west, inner sep=1pt] at (axis cs:8.7,3.394) {3.39$\times$};
\end{axis}
\begin{axis}[xmode=log, log basis x=2, scbase, xmax=10, at={(0.00cm,0)}, anchor=south west, width=2.85cm, height=1.15cm, ymin=0, ymax=75,
  title={\textbf{(b)} Cost per task (\$)}, xlabel={Number of agents}]
\addplot[plotorange, mark=*, mark size=1.4pt] coordinates {(1,23.570) (2,22.740) (4,37.240) (8,61.850)};
\node[font=\scriptsize, text=plotorange!85!black, anchor=south, inner sep=1pt] at (axis cs:1,26.57) {23.6};
\node[font=\scriptsize, text=plotorange!85!black, anchor=north, inner sep=1pt] at (axis cs:2,18.99) {22.7};
\node[font=\scriptsize, text=plotorange!85!black, anchor=south east, inner sep=1pt] at (axis cs:4,40.24) {37.2};
\node[font=\scriptsize, text=plotorange!85!black, anchor=south, inner sep=1pt] at (axis cs:8,64.85) {61.9};
\end{axis}
\begin{axis}[xmode=log, log basis x=2, scbase, xmax=10, at={(3.60cm,0)}, anchor=south west, width=2.85cm, height=1.15cm, ymin=0, ymax=28,
  title={\textbf{(c)} Cost per submission (\$)}, xlabel={Number of agents}]
\addplot[plotorange, mark=*, mark size=1.4pt] coordinates {(1,23.570) (2,11.370) (4,9.310) (8,7.731)};
\node[font=\scriptsize, text=plotorange!85!black, anchor=south, inner sep=1pt] at (axis cs:1,24.69) {23.6};
\node[font=\scriptsize, text=plotorange!85!black, anchor=south west, inner sep=1pt] at (axis cs:2,12.49) {11.4};
\node[font=\scriptsize, text=plotorange!85!black, anchor=south, inner sep=1pt] at (axis cs:4,10.43) {9.3};
\node[font=\scriptsize, text=plotorange!85!black, anchor=south, inner sep=1pt] at (axis cs:8,8.85) {7.7};
\end{axis}
\end{tikzpicture}
\caption{\textbf{Scaling on Terminal-Bench Science} (11 tasks; Claude Code, Opus~5.5). \textbf{(a)} Speedup over one agent, the ratio of mean latencies across the 11 tasks. Longer tasks gain more: the small panels show the three longest tasks, with single-agent latencies of 352, 216, and 229 minutes, which achieve speedups of 3.4--7.0$\times$ with eight agents. \textbf{(b)}, \textbf{(c)} Mean cost across the 11 tasks, per task (whole team) and per submission.}
\label{fig:scaling}
\end{figure}
\vspace{-1mm}

Figure~\ref{fig:scaling} shows how \toolName scales from one to eight agents on all 11 Terminal-Bench Science tasks. Mean latency falls from 162.6 minutes with one agent to 93.0, 69.4, and 56.9 minutes with two, four, and eight, achieving speedups of 1.75$\times$, 2.34$\times$, and 2.86$\times$. Longer tasks benefit more from additional agents: with eight agents, the four tasks that take a single agent over 200 minutes speed up by 2.9--7.0$\times$ (\emph{energy-routing} scales almost linearly at 6.96$\times$), whereas the other seven reach 1.7--2.5$\times$. Accuracy is 90.9\% with eight agents (vs.\ 93.9\% with four). From one to eight agents, cost per task rises from \$23.6 to \$61.9, while cost per submission falls from \$23.6 to \$7.7.

\begin{table*}[t]
\centering
\caption{\textbf{Ablation on Terminal-Bench Science} (11 tasks, four agents; Claude Code, Opus~5.5). Each variant disables one technique of \toolName. $\uparrow$/$\downarrow$: higher/lower is better. Speedup is relative to the single agent (162.55 min, Table~\ref{tab:main}). $\pm$ is the SD across three rounds.}
\label{tab:ablation}
\small
\setlength{\tabcolsep}{7pt}
\renewcommand{\arraystretch}{1.1}
\scalebox{0.9}{%
\begin{tabular}{lccccc}
\toprule
\textbf{Method} & \textbf{Accuracy (\%)}\,$\uparrow$ & \textbf{Latency (min)}\,$\downarrow$ & \textbf{Speedup}\,$\uparrow$ & \textbf{Cost/Task (\$)}\,$\downarrow$ & \textbf{Cost/Sub.\ (\$)}\,$\downarrow$ \\
\midrule
\oursrow \textbf{\toolName} & 93.94\std{5.25} & 69.42\std{2.91} & 2.34$\times$ & 37.24\std{2.09} & 9.31\std{0.52} \\
\methodsep
No speculation & 93.94\std{3.47} & 91.92\std{4.31} & 1.77$\times$ & 31.99\std{3.12} & 8.00\std{0.78} \\
\methodsep
Rollback & 92.42\std{1.31} & 121.03\std{11.55} & 1.34$\times$ & 57.92\std{5.07} & 14.48\std{1.27} \\
\methodsep
No adaptive gate & 93.18\std{2.27} & 70.72\std{3.60} & 2.30$\times$ & 43.11\std{4.34} & 10.78\std{1.09} \\
\bottomrule
\end{tabular}%
}
\end{table*}

\subsection{Case studies across domains}
\label{sec:speculation-case-studies}
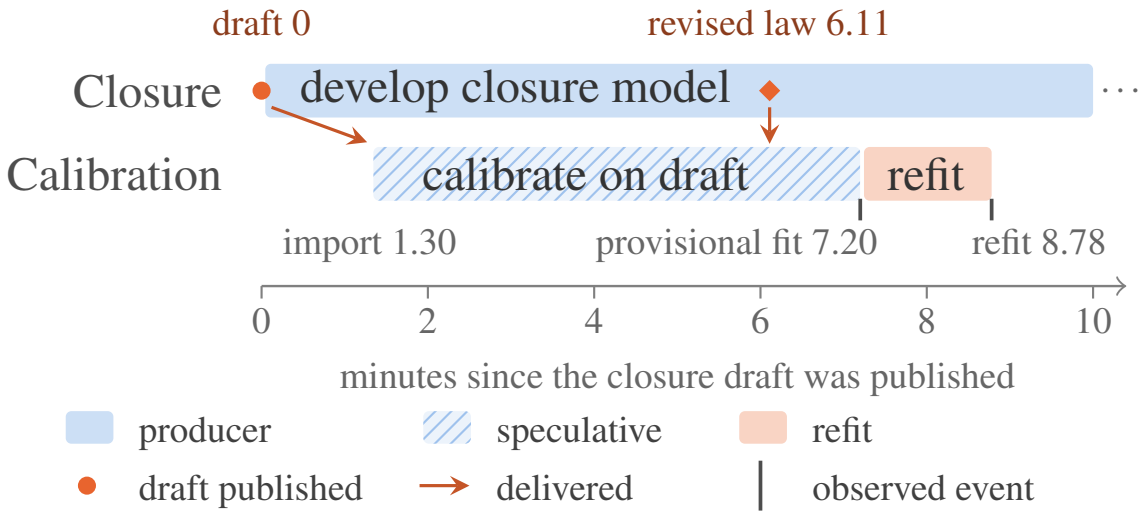
\begin{figure}[!h]
\centering
\definecolor{ovDep}{HTML}{2A78D6}\definecolor{ovFix}{HTML}{E8642E}\definecolor{ovVal}{HTML}{2E9A68}
\begin{tikzpicture}[x=0.55cm, y=0.55cm, font=\footnotesize,
seg/.style={draw=white, line width=0.7pt, rounded corners=1.4pt, inner sep=0pt, minimum height=0.38cm, anchor=west},
dep/.style={seg, fill=ovDep!24},
spec/.style={seg, fill=ovDep!9, hatch=ovDep!45},
fix/.style={seg, fill=ovFix!28},
val/.style={seg, fill=ovVal!26},
bt/.style={font=\footnotesize, anchor=west, inner sep=0pt, text=black!80},
bc/.style={font=\footnotesize, inner sep=0pt, text=black!80},
lbl/.style={anchor=east, font=\footnotesize, text=black!70},
ev/.style={font=\scriptsize, text=black!60, inner sep=0.5pt},
evo/.style={ev, text=ovFix!60!black},
up/.style={draw=black!70, line width=0.7pt},
dlv/.style={->, >=stealth, line width=0.6pt, draw=ovFix!85!black},
saved/.style={<->, >=stealth, ovVal!70!black, line width=0.5pt}]
\newcommand{\sseg}[4]{\node[#4, minimum width=#3cm*0.55-#2cm*0.55] at (#2,#1) {};}
\newcommand{\drft}[2]{\fill[ovFix] (#1,#2) circle (1.7pt);}
\newcommand{\evu}[2]{\draw[up] (#1,#2+0.3)--(#1,#2+0.56);}
\newcommand{\evd}[2]{\draw[up] (#1,#2-0.3)--(#1,#2-0.56);}
\node[lbl] at (-0.25,0) {Closure};\node[lbl] at (-0.25,-1) {Calibration};
\sseg{0}{0}{10.0}{dep}\node[ev, anchor=west] at (10.05,0) {\dots};\node[bt] at (0.45,0) {develop closure model};
\sseg{-1}{1.30}{7.20}{spec}\node[bc] at (3.9,-1) {calibrate on draft};
\sseg{-1}{7.20}{8.78}{fix}\node[bc] at (7.99,-1) {refit};
\drft{0}{0}\node[evo, anchor=south] at (0,0.62) {draft 0};
\draw[dlv] (0.12,-0.2)--(1.27,-0.62);
\node[ev, anchor=north] at (1.30,-1.62) {import 1.30};
\fill[ovFix] (6.11,0) +(0,2pt) -- +(2pt,0) -- +(0,-2pt) -- +(-2pt,0) -- cycle;
\node[evo, anchor=south] at (6.11,0.62) {revised law 6.11};
\draw[dlv] (6.11,-0.2)--(6.11,-0.64);
\evd{7.20}{-1}\node[ev, anchor=north east] at (7.45,-1.62) {provisional fit 7.20};
\evd{8.78}{-1}\node[ev, anchor=north west] at (8.5,-1.62) {refit 8.78};
\draw[->, black!50, line width=0.45pt] (0,-2.35)--(10.4,-2.35);
\foreach \t in {0,2,4,6,8,10} {\draw[black!50] (\t,-2.35)--(\t,-2.5); \node[font=\scriptsize, text=black!60, anchor=north, inner sep=1.5pt] at (\t,-2.5) {\t};}
\node[font=\scriptsize, text=black!60, anchor=north] at (5.0,-3.05) {minutes since the closure draft was published};
\begin{scope}[every node/.style={font=\scriptsize, text=black!75, text height=1.5ex, text depth=0.3ex}]
\node[dep, minimum width=0.34cm, minimum height=0.24cm, text height=0pt, text depth=0pt, anchor=west] at (-2.4,-4.05) {};\node[anchor=west] at (-1.7,-4.05) {producer};
\node[spec, minimum width=0.34cm, minimum height=0.24cm, text height=0pt, text depth=0pt, anchor=west] at (1.9,-4.05) {};\node[anchor=west] at (2.6,-4.05) {speculative};
\node[fix, minimum width=0.34cm, minimum height=0.24cm, text height=0pt, text depth=0pt, anchor=west] at (5.7,-4.05) {};\node[anchor=west] at (6.4,-4.05) {refit};
\end{scope}
\begin{scope}[every node/.style={font=\scriptsize, text=black!75, text height=1.5ex, text depth=0.3ex}]
\fill[ovFix] (-2.1,-4.75) circle (1.7pt);\node[anchor=west] at (-1.7,-4.75) {draft published};
\draw[dlv] (1.9,-4.75)--(2.5,-4.75);\node[anchor=west] at (2.6,-4.75) {delivered};
\draw[up] (6.0,-4.45)--(6.0,-5.05);\node[anchor=west] at (6.4,-4.75) {observed event};
\end{scope}
\end{tikzpicture}
\caption{\textbf{Model speculation in \emph{hysteretic-aquifer-control}.} A consumer agent builds its simulator and calibrates parameters on a producer's draft model, then refits when the revised model arrives.}
\label{fig:spec-science}
\end{figure}

\paragraph{Science: model speculation.}
In Terminal-Bench Science's \emph{hysteretic-aquifer-control}, a producer agent develops the aquifer's physics model while a consumer agent fits reaction and leakage parameters to 32 calibration experiments. The producer first publishes a neural-network approximation as a draft; the consumer imports it at 1.30 minutes and builds a batched simulator and fitting code around it. When the producer publishes the revised analytic model at 6.11 minutes, the consumer finishes its draft fit at 7.20 minutes, swaps in the analytic model, and refits at 8.78 minutes, keeping its simulator and fitting code (Figure~\ref{fig:spec-science}).


\begin{figure}[!h]
\centering
\definecolor{ovDep}{HTML}{2A78D6}\definecolor{ovFix}{HTML}{E8642E}\definecolor{ovVal}{HTML}{2E9A68}
\begin{tikzpicture}[x=0.55cm, y=0.55cm, font=\footnotesize,
seg/.style={draw=white, line width=0.7pt, rounded corners=1.4pt, inner sep=0pt, minimum height=0.38cm, anchor=west},
dep/.style={seg, fill=ovDep!24},
spec/.style={seg, fill=ovDep!9, hatch=ovDep!45},
fix/.style={seg, fill=ovFix!28},
val/.style={seg, fill=ovVal!26},
bt/.style={font=\footnotesize, anchor=west, inner sep=0pt, text=black!80},
bc/.style={font=\footnotesize, inner sep=0pt, text=black!80},
lbl/.style={anchor=east, font=\footnotesize, text=black!70},
ev/.style={font=\scriptsize, text=black!60, inner sep=0.5pt},
evo/.style={ev, text=ovFix!60!black},
up/.style={draw=black!70, line width=0.7pt},
dlv/.style={->, >=stealth, line width=0.6pt, draw=ovFix!85!black},
saved/.style={<->, >=stealth, ovVal!70!black, line width=0.5pt}]
\newcommand{\sseg}[4]{\node[#4, minimum width=#3cm*0.55-#2cm*0.55] at (#2,#1) {};}
\newcommand{\drft}[2]{\fill[ovFix] (#1,#2) circle (1.7pt);}
\newcommand{\evu}[2]{\draw[up] (#1,#2+0.3)--(#1,#2+0.56);}
\newcommand{\evd}[2]{\draw[up] (#1,#2-0.3)--(#1,#2-0.56);}
\node[lbl] at (-0.25,0) {Core};\node[lbl] at (-0.25,-1) {Module};
\sseg{0}{0}{7.74}{dep}\node[bc] at (3.87,0) {implement core};
\sseg{-1}{0.63}{5.79}{spec}\node[bc] at (3.0,-1) {build module on draft};
\drft{0}{0}\node[evo, anchor=south] at (0,0.62) {draft 0};
\draw[dlv] (0.12,-0.2)--(0.6,-0.62);
\node[ev, anchor=north] at (0.63,-1.62) {import 0.63};
\draw[dlv] (5.30,-0.64)--(5.30,-0.36);
\node[evo, anchor=south] at (4.9,0.62) {fix shared 5.30};
\evu{7.74}{0}\node[ev, anchor=south] at (7.74,0.62) {done 7.74};
\evd{5.79}{-1}\node[ev, anchor=north] at (5.79,-1.62) {done 5.79};
\draw[saved] (5.9,-1)--(7.64,-1);
\node[ev, anchor=west, text=ovVal!45!black, font=\scriptsize\itshape, align=left] at (7.85,-1) {1.95 min\\[-2pt]before core};
\draw[->, black!50, line width=0.45pt] (0,-2.35)--(8.4,-2.35);
\foreach \t in {0,2,4,6,8} {\draw[black!50] (\t,-2.35)--(\t,-2.5); \node[font=\scriptsize, text=black!60, anchor=north, inner sep=1.5pt] at (\t,-2.5) {\t};}
\node[font=\scriptsize, text=black!60, anchor=north] at (4.0,-3.05) {minutes since the core draft was published};
\begin{scope}[every node/.style={font=\scriptsize, text=black!75, text height=1.5ex, text depth=0.3ex}]
\node[dep, minimum width=0.34cm, minimum height=0.24cm, text height=0pt, text depth=0pt, anchor=west] at (-2.4,-4.05) {};\node[anchor=west] at (-1.7,-4.05) {producer};
\node[spec, minimum width=0.34cm, minimum height=0.24cm, text height=0pt, text depth=0pt, anchor=west] at (1.9,-4.05) {};\node[anchor=west] at (2.6,-4.05) {speculative};
\end{scope}
\begin{scope}[every node/.style={font=\scriptsize, text=black!75, text height=1.5ex, text depth=0.3ex}]
\fill[ovFix] (-2.1,-4.75) circle (1.7pt);\node[anchor=west] at (-1.7,-4.75) {draft published};
\draw[dlv] (1.9,-4.75)--(2.5,-4.75);\node[anchor=west] at (2.6,-4.75) {delivered};
\draw[up] (6.0,-4.45)--(6.0,-5.05);\node[anchor=west] at (6.4,-4.75) {observed event};
\end{scope}
\end{tikzpicture}
\caption{\textbf{Interface speculation in \emph{lazy-recursive-schemas}.} A consumer agent implements a parser and formatter on a producer agent's draft class, catches a bug in the draft and shares a fix, and finishes 1.95 minutes before the producer.}
\label{fig:spec-coding}
\end{figure}
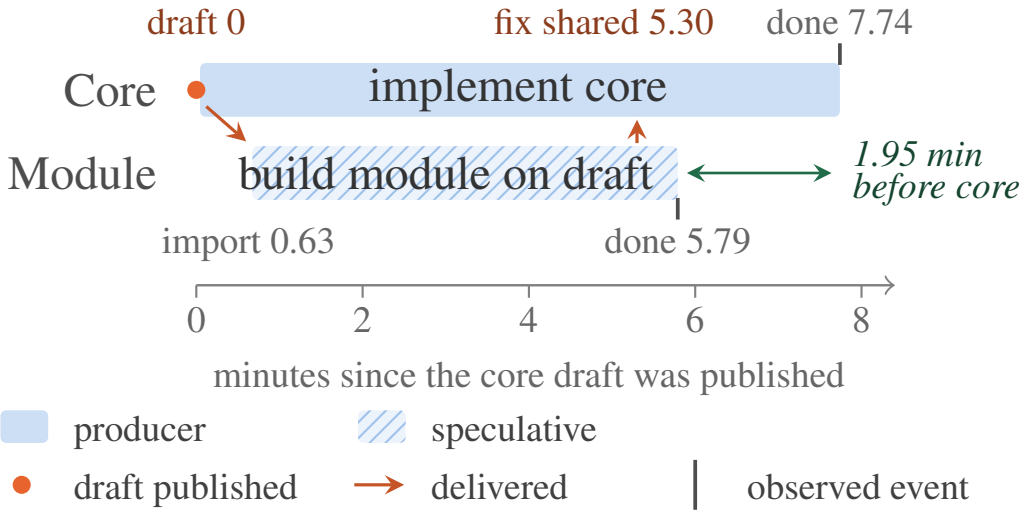

\paragraph{Coding: interface speculation.}
In DeepSWE's \emph{lazy-recursive-schemas}, a consumer agent imports a producer agent's draft of the core lazy-schema class 0.63 minutes after it is published and builds the dependent runtime module on it while the producer keeps implementing the core. Building on the draft also tests it: at 5.30 minutes, the consumer finds that cloning a self-referential schema causes an infinite loop and posts the failure with a fix. It finishes its module at 5.79 minutes, 1.95 minutes before the producer marks the core done (Figure~\ref{fig:spec-coding}).

\begin{figure}[!h]
\centering
\definecolor{ovDep}{HTML}{2A78D6}\definecolor{ovFix}{HTML}{E8642E}\definecolor{ovVal}{HTML}{2E9A68}
\begin{tikzpicture}[x=0.55cm, y=0.55cm, font=\footnotesize,
seg/.style={draw=white, line width=0.7pt, rounded corners=1.4pt, inner sep=0pt, minimum height=0.38cm, anchor=west},
dep/.style={seg, fill=ovDep!24},
spec/.style={seg, fill=ovDep!9, hatch=ovDep!45},
fix/.style={seg, fill=ovFix!28},
val/.style={seg, fill=ovVal!26},
bt/.style={font=\footnotesize, anchor=west, inner sep=0pt, text=black!80},
bc/.style={font=\footnotesize, inner sep=0pt, text=black!80},
lbl/.style={anchor=east, font=\footnotesize, text=black!70},
ev/.style={font=\scriptsize, text=black!60, inner sep=0.5pt},
evo/.style={ev, text=ovFix!60!black},
up/.style={draw=black!70, line width=0.7pt},
dlv/.style={->, >=stealth, line width=0.6pt, draw=ovFix!85!black},
saved/.style={<->, >=stealth, ovVal!70!black, line width=0.5pt}]
\newcommand{\sseg}[4]{\node[#4, minimum width=#3cm*0.55-#2cm*0.55] at (#2,#1) {};}
\newcommand{\drft}[2]{\fill[ovFix] (#1,#2) circle (1.7pt);}
\newcommand{\evu}[2]{\draw[up] (#1,#2+0.3)--(#1,#2+0.56);}
\newcommand{\evd}[2]{\draw[up] (#1,#2-0.3)--(#1,#2-0.56);}
\node[lbl] at (-0.25,0) {Lemmas};\node[lbl] at (-0.25,-1) {Proof};
\sseg{0}{0}{9.66}{dep}\node[bt] at (0.45,0) {prove geometry and base-case lemmas};
\sseg{-1}{0}{3.99}{spec}\node[bc] at (2.0,-1) {conditional proof};
\draw[black!20, line width=0.5pt] (3.99,-1)--(9.66,-1);
\node[ev, fill=white, inner sep=1pt] at (7.8,-1) {waits for base case};
\sseg{-1}{9.66}{11.24}{val}
\drft{0}{0}\node[evo, anchor=south] at (0,0.62) {statements 0};
\evu{5.81}{0}\node[ev, anchor=south] at (5.81,0.62) {geometry 5.81};
\evu{9.66}{0}\node[ev, anchor=south] at (9.9,0.62) {base case 9.66};
\draw[dlv] (5.87,-0.2)--(6.1,-0.62);
\draw[dlv] (9.72,-0.2)--(9.95,-0.62);
\evd{3.99}{-1}\node[ev, anchor=north] at (3.99,-1.62) {checked 3.99};
\evd{6.0}{-1}\node[ev, anchor=north west] at (5.85,-1.62) {applied 6.00};
\evd{11.24}{-1}\node[ev, anchor=north] at (10.9,-1.62) {full proof 11.24};
\draw[->, black!50, line width=0.45pt] (0,-2.35)--(12.4,-2.35);
\foreach \t in {0,2,4,6,8,10,12} {\draw[black!50] (\t,-2.35)--(\t,-2.5); \node[font=\scriptsize, text=black!60, anchor=north, inner sep=1.5pt] at (\t,-2.5) {\t};}
\node[font=\scriptsize, text=black!60, anchor=north] at (6.0,-3.05) {minutes since the lemma statements were published};
\begin{scope}[every node/.style={font=\scriptsize, text=black!75, text height=1.5ex, text depth=0.3ex}]
\node[dep, minimum width=0.34cm, minimum height=0.24cm, text height=0pt, text depth=0pt, anchor=west] at (-2.4,-4.05) {};\node[anchor=west] at (-1.7,-4.05) {producer};
\node[spec, minimum width=0.34cm, minimum height=0.24cm, text height=0pt, text depth=0pt, anchor=west] at (1.9,-4.05) {};\node[anchor=west] at (2.6,-4.05) {speculative};
\node[val, minimum width=0.34cm, minimum height=0.24cm, text height=0pt, text depth=0pt, anchor=west] at (5.7,-4.05) {};\node[anchor=west] at (6.4,-4.05) {final check};
\end{scope}
\begin{scope}[every node/.style={font=\scriptsize, text=black!75, text height=1.5ex, text depth=0.3ex}]
\fill[ovFix] (-2.1,-4.75) circle (1.7pt);\node[anchor=west] at (-1.7,-4.75) {draft published};
\draw[dlv] (1.9,-4.75)--(2.5,-4.75);\node[anchor=west] at (2.6,-4.75) {delivered};
\draw[up] (6.0,-4.45)--(6.0,-5.05);\node[anchor=west] at (6.4,-4.75) {observed event};
\end{scope}
\end{tikzpicture}
\caption{\textbf{Lemma speculation in \emph{Erd\H{o}s \#1007}.} A consumer agent proves the inductive step assuming two lemma statements from producers, then applies each lemma proof as it arrives and checks the full proof.}
\label{fig:spec-math}
\end{figure}
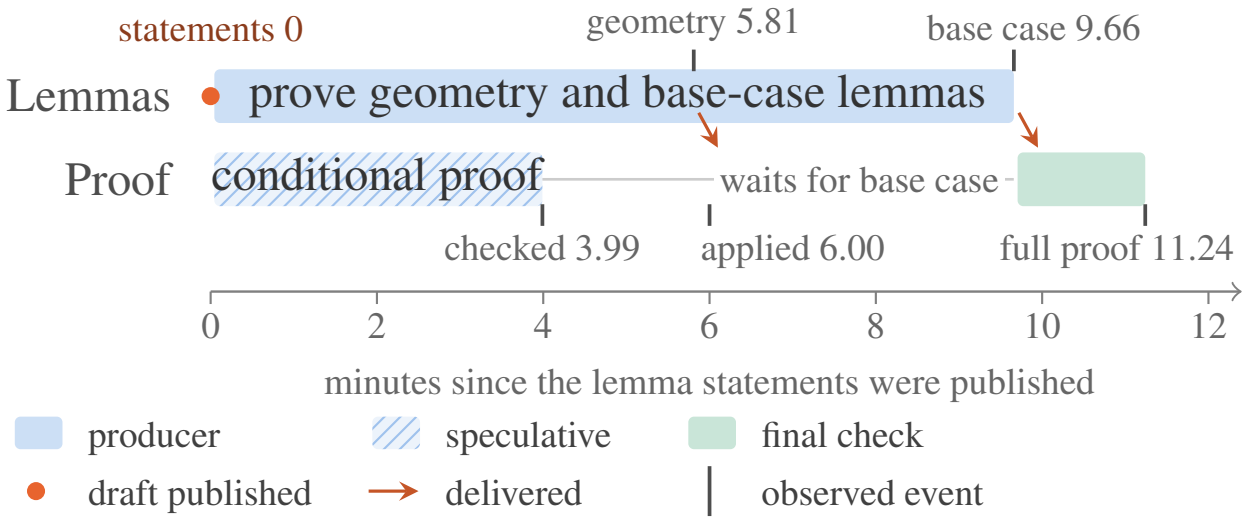

\paragraph{Math: lemma speculation.}
In the Lean task \emph{Erd\H{o}s \#1007}, proving the lower bound by induction relies on a geometric lemma and a base-case lemma. Producer agents publish the statements of both lemmas before proving them; a consumer agent immediately assumes those statements as hypotheses, writes the inductive proof, and checks it at 3.99 minutes. The geometry proof arrives at 5.81 minutes and the consumer applies it shortly after, leaving the base case as its only hypothesis. Compiling with the real base-case proof is the one step that cannot start early: the proof arrives at 9.66 minutes, and the complete proof passes a local build and axiom check 1.58 minutes later, at 11.24 minutes (Figure~\ref{fig:spec-math}). For a proof to be officially accepted, all assumed lemmas must be proved and the original theorem statement preserved, so speculation cannot weaken the final result.

\subsection{Ablation study}
\label{sec:eval-ablation}

To isolate each technique of \toolName, we disable one at a time with four agents on all 11 Terminal-Bench Science tasks (Table~\ref{tab:ablation}). \emph{No speculation} exposes only completed subtasks, so idle agents wait rather than starting subtasks that depend on in-progress work. \emph{Rollback} keeps speculation but replaces rollback-free revision: when a draft changes, the consumer discards its local edits, rolls its session back to the point before it began speculating, and restarts the dependent subtask. \emph{No adaptive gate} lets idle agents speculate without scoring candidate subtasks first (\S\ref{sec:drafts}).

Without speculation, latency rises from 69.4 to 91.9 minutes (1.77$\times$ vs.\ 2.34$\times$ over a single agent); accuracy is unchanged, so speculation trades 16\% higher cost per task (\$37.24 vs.\ \$31.99) for 24\% lower latency. Rollback is the worst variant, running slower than not speculating (121.0 minutes, 1.34$\times$) at 56\% higher cost per task than \toolName. With four agents, 38\% of the cost goes to speculative work on drafts that later change (Figure~\ref{fig:activity}c); rollback discards and redoes this work, whereas rollback-free revision preserves it for 6.6\%. Speculation therefore pays off only with rollback-free revision. Without the adaptive gate, accuracy and latency stay within one SD (93.2\% and 70.7 minutes), but the gate saves 14\% per task (\$37.24 vs.\ \$43.11) by filtering out speculation that would not shorten the run.

\subsection{Speculation threshold}
\label{sec:eval-threshold}

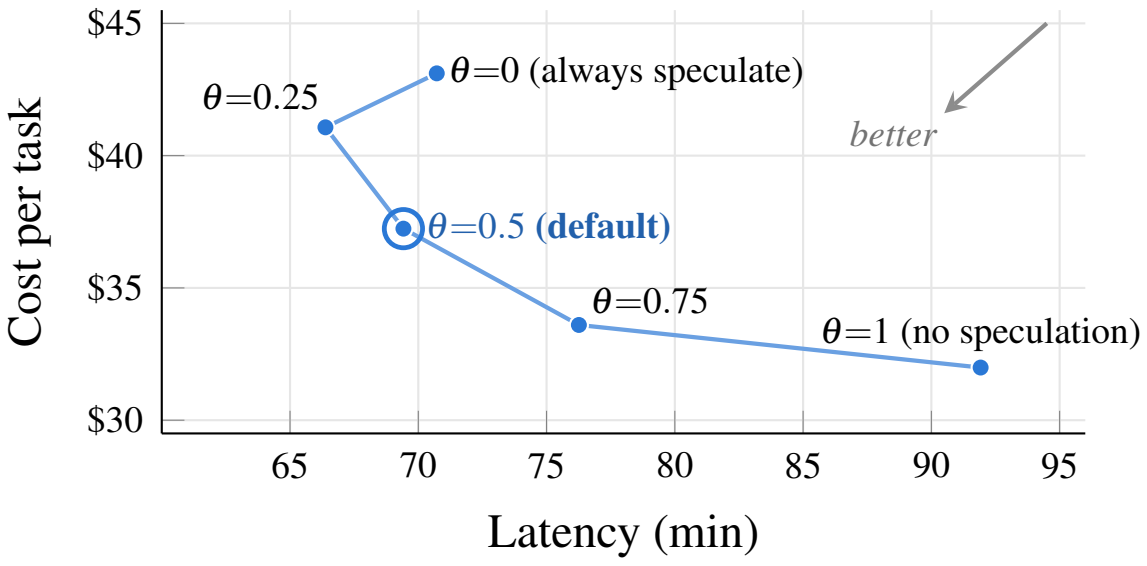
\begin{figure}[t]
\centering
\definecolor{cSpec}{HTML}{2A78D6}
\begin{tikzpicture}
\begin{axis}[scale only axis, width=0.74\columnwidth, height=2.8cm,
  xmin=60, xmax=96, ymin=29.5, ymax=45.5,
  xtick={65,70,75,80,85,90,95}, ytick={30,35,40,45},
  yticklabels={\$30,\$35,\$40,\$45},
  xlabel={Latency (min)}, ylabel={Cost per task},
  axis x line*=bottom, axis y line*=left, xmajorgrids, ymajorgrids, grid style={black!10},
  tick label style={font=\scriptsize}, label style={font=\footnotesize}, clip=false]
\addplot[color=cSpec!70, line width=0.8pt, mark=*, mark size=1.7pt, mark options={fill=cSpec, draw=white, line width=0.4pt}]
  coordinates {(70.72,43.11) (66.38,41.07) (69.42,37.24) (76.26,33.60) (91.92,31.99)};
\draw[cSpec, line width=0.9pt] (axis cs:69.42,37.24) circle (3.6pt);
\node[font=\scriptsize, anchor=west, inner sep=2pt] at (axis cs:70.72,43.11) {$\theta{=}0$ (always speculate)};
\node[font=\scriptsize, anchor=south east, inner sep=2pt] at (axis cs:66.6,41.3) {$\theta{=}0.25$};
\node[font=\scriptsize\bfseries, text=cSpec!80!black, anchor=west, inner sep=4pt] at (axis cs:69.42,37.24) {$\boldsymbol{\theta{=}0.5}$ (default)};
\node[font=\scriptsize, anchor=south west, inner sep=2pt] at (axis cs:76.26,33.60) {$\theta{=}0.75$};
\node[font=\scriptsize, anchor=south, inner sep=3pt] at (axis cs:91.92,31.99) {$\theta{=}1$ (no speculation)};
\draw[->, >=stealth, line width=0.8pt, black!45] (axis cs:94.5,45) -- (axis cs:90.5,41.6) node[anchor=north east, font=\scriptsize\itshape, text=black!55, inner sep=1pt] {better};
\end{axis}
\end{tikzpicture}
\caption{\textbf{Tuning the speculation threshold} $\theta$ on Terminal-Bench Science (11 tasks, four agents; Claude Code). Each point is the mean over three rounds. $\theta{=}0$ is the no-gate (always speculate) variant and $\theta{=}1$ the no-speculation variant of Table~\ref{tab:ablation}.}
\label{fig:gate}
\end{figure}

Figure~\ref{fig:gate} shows how the adaptive gate's threshold $\theta$ (\S\ref{sec:drafts}) affects latency and cost under the same setup as the ablation (11 Terminal-Bench Science tasks, four agents), with similar accuracy across settings. Speculating at every opportunity ($\theta{=}0$) is dominated by $\theta{=}0.25$, which is both faster (66.4 vs.\ 70.7 minutes) and cheaper (\$41.07 vs.\ \$43.11): at $\theta{=}0$, agents speculate on low-quality drafts whose revisions outweigh the time saved by working in parallel. Beyond $\theta{=}0.25$, raising the threshold reduces cost at the expense of latency, reaching \$31.99 per task at 91.9 minutes when agents no longer speculate ($\theta{=}1$). The default $\theta{=}0.5$ is 5\% slower than $\theta{=}0.25$ but 9\% cheaper, keeping latency close to the fastest setting while reducing cost.

\subsection{Time and cost of speculation}
\label{sec:eval-ratio}\label{sec:eval-cost}

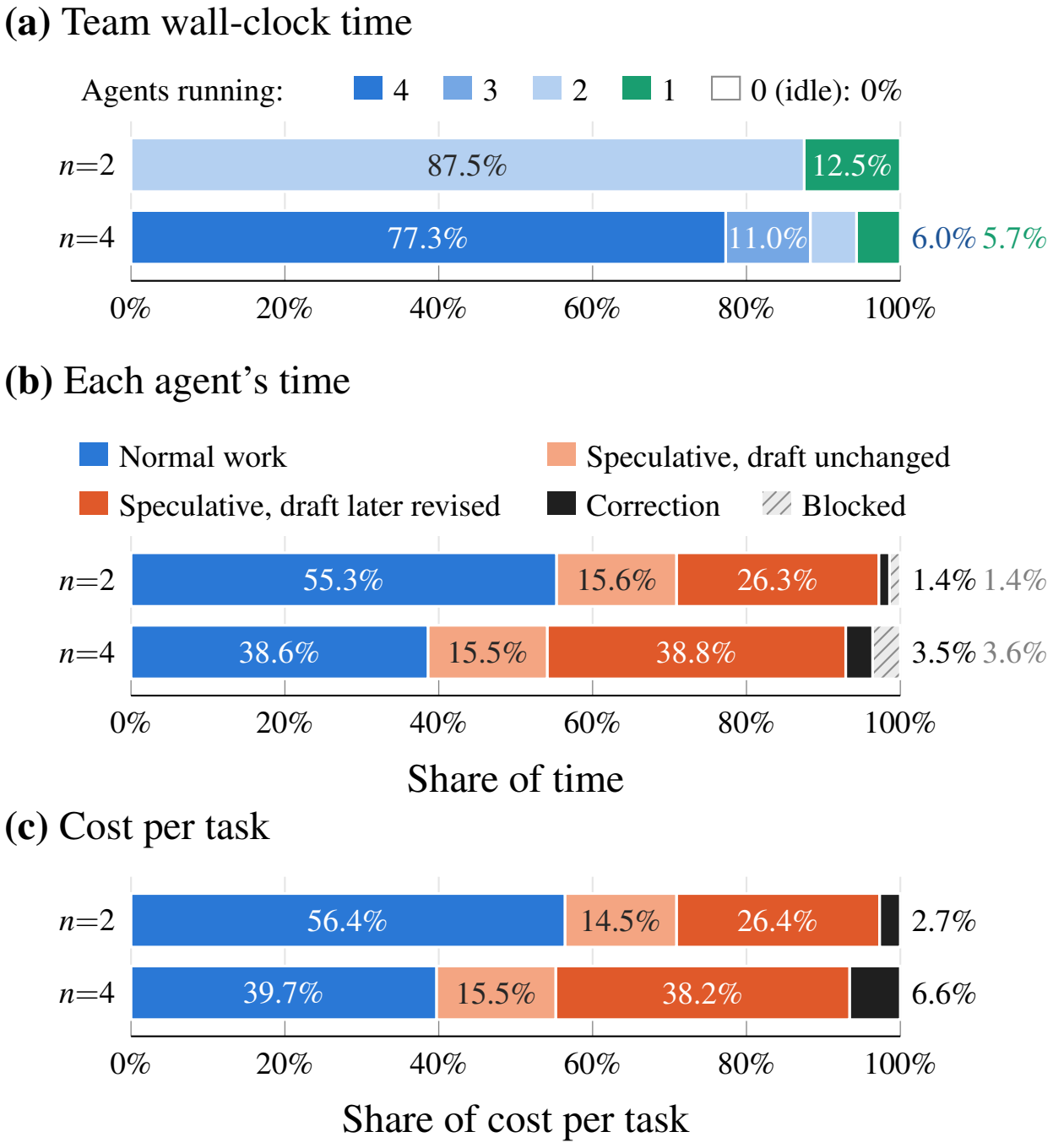
\begin{figure}[!h]
\centering
\definecolor{cNorm}{HTML}{2A78D6}\definecolor{cSpecL}{HTML}{F4A582}\definecolor{cSpecD}{HTML}{E0592A}\definecolor{cCorr}{HTML}{1F1F1F}\definecolor{cOne}{HTML}{199E70}
\begin{tikzpicture}
\begin{axis}[xbar stacked, bar width=0.42cm, scale only axis, width=0.73\columnwidth, height=1.25cm, xmin=0, xmax=100, ymin=-0.6, ymax=1.6, ytick={0,1}, yticklabels={$n{=}4$,$n{=}2$}, xtick={0,20,40,60,80,100}, axis x line*=bottom, axis y line*=left, y axis line style={draw=none}, ytick style={draw=none}, xmajorgrids, grid style={black!10}, tick label style={font=\scriptsize}, label style={font=\footnotesize}, title style={font=\footnotesize, anchor=south west, at={(-0.12,1)}, inner sep=1pt}, legend style={font=\scriptsize, draw=none, fill=none, at={(0.5,1.04)}, anchor=south, legend columns=2, cells={anchor=west}, /tikz/every even column/.append style={column sep=8pt}}, legend image code/.code={\path[#1] (0cm,-0.08cm) rectangle (0.22cm,0.1cm);}, clip=false, name=sys, at={(0,0)}, xticklabel={\pgfmathprintnumber{\tick}\%}, xlabel={}]
\addplot[fill=cNorm, draw=white, line width=0.6pt] coordinates {(0,1) (77.3,0)};
\addplot[fill=cNorm!65, draw=white, line width=0.6pt] coordinates {(0,1) (11.0,0)};
\addplot[fill=cNorm!35, draw=white, line width=0.6pt] coordinates {(87.5,1) (6.0,0)};
\addplot[fill=cOne, draw=white, line width=0.6pt] coordinates {(12.5,1) (5.7,0)};
\coordinate (Lsys2two) at (axis cs:43.75,1);
\coordinate (Lsys2one) at (axis cs:93.75,1);
\coordinate (Lsys4four) at (axis cs:38.65,0);
\coordinate (Lsys4three) at (axis cs:82.80,0);
\node[font=\scriptsize, anchor=west, inner sep=1pt] at (axis cs:100.8,0) {\textcolor{cNorm!70!black}{6.0\%}\,\textcolor{cOne}{5.7\%}};
\end{axis}
\begin{scope}[shift={(sys.north west)}, lk/.style={font=\scriptsize, anchor=west, inner sep=0pt, text height=1.5ex, text depth=0.25ex}]
\def\lkey#1#2#3#4{\path[#3] (#1,#2-0.08) rectangle (#1+0.22,#2+0.1); \node[lk] at (#1+0.3,#2+0.01) {#4};}
\node[lk] at (-0.40,0.26) {Agents running:};
\lkey{1.75}{0.25}{fill=cNorm}{4}
\lkey{2.45}{0.25}{fill=cNorm!65}{3}
\lkey{3.15}{0.25}{fill=cNorm!35}{2}
\lkey{3.85}{0.25}{fill=cOne}{1}
\lkey{4.55}{0.25}{fill=white, draw=black!45, line width=0.4pt}{0 (idle): 0\%}
\end{scope}
\node[font=\footnotesize, anchor=south west, inner sep=0pt, xshift=-1.0cm, yshift=0.62cm] at (sys.north west) {\textbf{(a)} Team wall-clock time};
\begin{axis}[xbar stacked, bar width=0.42cm, scale only axis, width=0.73\columnwidth, height=1.25cm, xmin=0, xmax=100, ymin=-0.6, ymax=1.6, ytick={0,1}, yticklabels={$n{=}4$,$n{=}2$}, xtick={0,20,40,60,80,100}, axis x line*=bottom, axis y line*=left, y axis line style={draw=none}, ytick style={draw=none}, xmajorgrids, grid style={black!10}, tick label style={font=\scriptsize}, label style={font=\footnotesize}, title style={font=\footnotesize, anchor=south west, at={(-0.12,1)}, inner sep=1pt}, legend style={font=\scriptsize, draw=none, fill=none, at={(0.5,1.04)}, anchor=south, legend columns=2, cells={anchor=west}, /tikz/every even column/.append style={column sep=8pt}}, legend image code/.code={\path[#1] (0cm,-0.08cm) rectangle (0.22cm,0.1cm);}, clip=false, name=agt, at={(0,-3.25cm)}, xticklabel={\pgfmathprintnumber{\tick}\%}, xlabel={Share of time}]
\addplot[fill=cNorm, draw=white, line width=0.6pt] coordinates {(55.3,1) (38.6,0)};
\addplot[fill=cSpecL, draw=white, line width=0.6pt] coordinates {(15.6,1) (15.5,0)};
\addplot[fill=cSpecD, draw=white, line width=0.6pt] coordinates {(26.3,1) (38.8,0)};
\addplot[fill=cCorr, draw=white, line width=0.6pt] coordinates {(1.4,1) (3.5,0)};
\addplot[fill=black!8, hatch=black!45, draw=white, line width=0.6pt] coordinates {(1.4,1) (3.6,0)};
\coordinate (Lagtspec2normal) at (axis cs:27.67,1);
\coordinate (Lagtspec2speckept) at (axis cs:63.14,1);
\coordinate (Lagtspec2specrevised) at (axis cs:84.07,1);
\node[font=\scriptsize, anchor=west, inner sep=1pt] at (axis cs:100.8,1) {\textcolor{black}{1.4\%}\,\textcolor{black!50}{1.4\%}};
\coordinate (Lagtspec4normal) at (axis cs:19.30,0);
\coordinate (Lagtspec4speckept) at (axis cs:46.35,0);
\coordinate (Lagtspec4specrevised) at (axis cs:73.51,0);
\node[font=\scriptsize, anchor=west, inner sep=1pt] at (axis cs:100.8,0) {\textcolor{black}{3.5\%}\,\textcolor{black!50}{3.6\%}};
\end{axis}
\begin{scope}[shift={(agt.north west)}, lk/.style={font=\scriptsize, anchor=west, inner sep=0pt, text height=1.5ex, text depth=0.25ex}]
\def\lkey#1#2#3#4{\path[#3] (#1,#2-0.08) rectangle (#1+0.22,#2+0.1); \node[lk] at (#1+0.3,#2+0.01) {#4};}
\lkey{-0.40}{0.63}{fill=cNorm}{Normal work}
\lkey{3.26}{0.63}{fill=cSpecL}{Speculative, draft unchanged}
\lkey{-0.40}{0.25}{fill=cSpecD}{Speculative, draft later revised}
\lkey{3.26}{0.25}{fill=cCorr}{Correction}
\lkey{4.95}{0.25}{fill=black!8, hatch=black!45}{Blocked}
\end{scope}
\node[font=\footnotesize, anchor=south west, inner sep=0pt, xshift=-1.0cm, yshift=1.04cm] at (agt.north west) {\textbf{(b)} Each agent's time};
\node[font=\scriptsize, text=black!85] at (Lsys2two) {87.5\%};
\node[font=\scriptsize, text=white] at (Lsys2one) {12.5\%};
\node[font=\scriptsize, text=white] at (Lsys4four) {77.3\%};
\node[font=\scriptsize, text=white] at (Lsys4three) {11.0\%};
\node[font=\scriptsize, text=white] at (Lagtspec2normal) {55.3\%};
\node[font=\scriptsize, text=black!85] at (Lagtspec2speckept) {15.6\%};
\node[font=\scriptsize, text=white] at (Lagtspec2specrevised) {26.3\%};
\node[font=\scriptsize, text=white] at (Lagtspec4normal) {38.6\%};
\node[font=\scriptsize, text=black!85] at (Lagtspec4speckept) {15.5\%};
\node[font=\scriptsize, text=white] at (Lagtspec4specrevised) {38.8\%};
\begin{axis}[xbar stacked, bar width=0.42cm, scale only axis, width=0.73\columnwidth, height=1.25cm,
  xmin=0, xmax=100, ymin=-0.6, ymax=1.6, ytick={0,1}, yticklabels={$n{=}4$,$n{=}2$},
  xtick={0,20,40,60,80,100}, xticklabel={\pgfmathprintnumber{\tick}\%}, xlabel={Share of cost per task},
  axis x line*=bottom, axis y line*=left, y axis line style={draw=none}, ytick style={draw=none}, xmajorgrids, grid style={black!10},
  tick label style={font=\scriptsize}, label style={font=\footnotesize},
  legend style={font=\scriptsize, draw=none, fill=none, at={(0.5,1.04)}, anchor=south, legend columns=2,
    cells={anchor=west}, /tikz/every even column/.append style={column sep=8pt}},
  legend image code/.code={\path[#1] (0cm,-0.08cm) rectangle (0.22cm,0.1cm);}, clip=false, name=cst, at={(0,-5.92cm)}]
\addplot[fill=cNorm, draw=white, line width=0.6pt] coordinates {(56.4,1) (39.7,0)};
\addplot[fill=cSpecL, draw=white, line width=0.6pt] coordinates {(14.5,1) (15.5,0)};
\addplot[fill=cSpecD, draw=white, line width=0.6pt] coordinates {(26.4,1) (38.2,0)};
\addplot[fill=cCorr, draw=white, line width=0.6pt] coordinates {(2.7,1) (6.6,0)};
\coordinate (Lspec2normal) at (axis cs:28.18,1);
\coordinate (Lspec2spec_kept) at (axis cs:63.63,1);
\coordinate (Lspec2spec_revised) at (axis cs:84.07,1);
\node[font=\scriptsize, anchor=west, inner sep=1pt] at (axis cs:100.8,1) {2.7\%};
\coordinate (Lspec4normal) at (axis cs:19.84,0);
\coordinate (Lspec4spec_kept) at (axis cs:47.45,0);
\coordinate (Lspec4spec_revised) at (axis cs:74.30,0);
\node[font=\scriptsize, anchor=west, inner sep=1pt] at (axis cs:100.8,0) {6.6\%};
\end{axis}
\node[font=\footnotesize, anchor=south west, inner sep=0pt, xshift=-1.0cm, yshift=0.22cm] at (cst.north west) {\textbf{(c)} Cost per task};
\node[font=\scriptsize, text=white] at (Lspec2normal) {56.4\%};
\node[font=\scriptsize, text=black!85] at (Lspec2spec_kept) {14.5\%};
\node[font=\scriptsize, text=white] at (Lspec2spec_revised) {26.4\%};
\node[font=\scriptsize, text=white] at (Lspec4normal) {39.7\%};
\node[font=\scriptsize, text=black!85] at (Lspec4spec_kept) {15.5\%};
\node[font=\scriptsize, text=white] at (Lspec4spec_revised) {38.2\%};
\end{tikzpicture}
\caption{\textbf{Where time and cost go} on Terminal-Bench Science (11 tasks, three rounds each; Claude Code, Opus~5.5). \textbf{(a)} Share of the team's wall-clock time, from the first agent's start to the last agent's end, by the number of agents running (in their session and not blocked on the board). At no time are all agents idle. \textbf{(b)} Share of each agent's session and \textbf{(c)} share of the cost per task, by kind of model call: speculative calls start while the agent holds a peer's unfinished draft of a solution file and are split by whether that draft is later revised; correction calls apply a newer version of a held file and resolve merge conflicts; all other calls are normal work.}
\label{fig:activity}\label{fig:cost}
\end{figure}

Figure~\ref{fig:activity} shows how agents spend their time across all 11 Terminal-Bench Science tasks. In team wall-clock time (Figure~\ref{fig:activity}a), at least two agents run concurrently for 87.5\% of the time with two agents and 94.3\% with four (all four for 77.3\%), and the team is never completely idle. Per agent (Figure~\ref{fig:activity}b), speculative work (building on a peer's draft) accounts for 41.9\% of session time with two agents and 54.3\% with four, whereas revising work after a draft changes takes only 1.4\% and 3.5\%. As the team grows, a larger share of execution runs before its inputs are final, overlapping work that the dependency wall would otherwise serialize.

Figure~\ref{fig:activity}c shows the corresponding breakdown of cost per task. Speculative work accounts for 40.9\% of the cost with two agents and 53.7\% with four, including 26.4\% and 38.2\% on drafts that are later revised. Whereas a rollback-based system would discard and repeat that work, \toolName merges each update into the consumer's local copy (\S\ref{sec:correction}); revision takes only 2.7\% and 6.6\% of the cost per task, or about a tenth and a sixth of the speculative work it preserves.

\subsection{Effective context}
\label{sec:eval-context}

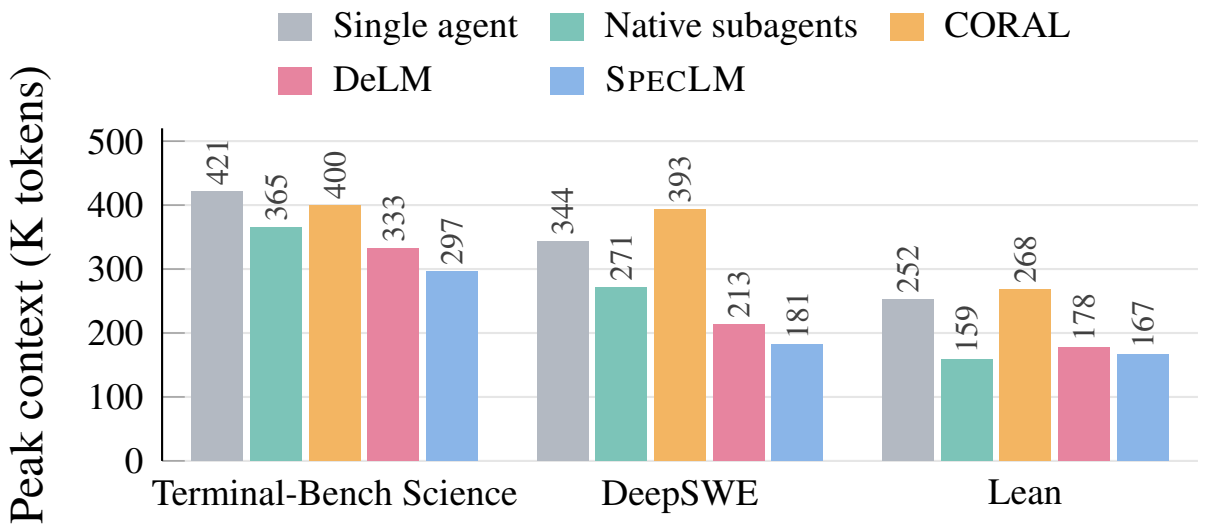
\begin{figure}[t]
\centering
\definecolor{cSingle}{HTML}{B3B9C2}\definecolor{cNative}{HTML}{7CC4B8}\definecolor{cCoral}{HTML}{F3B562}
\definecolor{cDelm}{HTML}{E7849F}\definecolor{cSpec}{HTML}{2A78D6}
\begin{tikzpicture}
\begin{axis}[
  scale only axis, width=0.83\columnwidth, height=2.2cm,
  xmin=0.5, xmax=3.5, ymin=0, ymax=520,
  xtick={1,2,3}, xticklabels={Terminal-Bench Science,DeepSWE,Lean},
  ytick={0,100,200,300,400,500},
  ylabel={Peak context (K tokens)},
  axis x line*=bottom, axis y line*=left, x axis line style={draw=none}, xtick style={draw=none},
  ymajorgrids, grid style={black!10},
  tick label style={font=\scriptsize}, label style={font=\footnotesize},
  legend style={font=\scriptsize, draw=none, fill=none, at={(0.5,1.02)}, anchor=south,
                legend columns=3, column sep=2pt, cells={anchor=west}, /tikz/every even column/.append style={column sep=4pt}},
  legend image code/.code={\path[#1] (0cm,-0.08cm) rectangle (0.22cm,0.1cm);},
  clip=false,
]
\addplot[fill=cSingle, draw=none, line width=0.5pt] coordinates {(0.5850,0) (0.5850,420.7) (0.7350,420.7) (0.7350,0)} -- cycle;
\addlegendentry{Single agent}
\node[font=\tiny, rotate=90, anchor=west, inner sep=1pt, text=black!75] at (axis cs:0.6600,420.7) {421};
\addplot[fill=cSingle, draw=none, line width=0.5pt, forget plot] coordinates {(1.5850,0) (1.5850,343.5) (1.7350,343.5) (1.7350,0)} -- cycle;
\node[font=\tiny, rotate=90, anchor=west, inner sep=1pt, text=black!75] at (axis cs:1.6600,343.5) {344};
\addplot[fill=cSingle, draw=none, line width=0.5pt, forget plot] coordinates {(2.5850,0) (2.5850,252.3) (2.7350,252.3) (2.7350,0)} -- cycle;
\node[font=\tiny, rotate=90, anchor=west, inner sep=1pt, text=black!75] at (axis cs:2.6600,252.3) {252};
\addplot[fill=cNative, draw=none, line width=0.5pt] coordinates {(0.7550,0) (0.7550,365.0) (0.9050,365.0) (0.9050,0)} -- cycle;
\addlegendentry{Native subagents}
\node[font=\tiny, rotate=90, anchor=west, inner sep=1pt, text=black!75] at (axis cs:0.8300,365.0) {365};
\addplot[fill=cNative, draw=none, line width=0.5pt, forget plot] coordinates {(1.7550,0) (1.7550,271.4) (1.9050,271.4) (1.9050,0)} -- cycle;
\node[font=\tiny, rotate=90, anchor=west, inner sep=1pt, text=black!75] at (axis cs:1.8300,271.4) {271};
\addplot[fill=cNative, draw=none, line width=0.5pt, forget plot] coordinates {(2.7550,0) (2.7550,159.0) (2.9050,159.0) (2.9050,0)} -- cycle;
\node[font=\tiny, rotate=90, anchor=west, inner sep=1pt, text=black!75] at (axis cs:2.8300,159.0) {159};
\addplot[fill=cCoral, draw=none, line width=0.5pt] coordinates {(0.9250,0) (0.9250,400.2) (1.0750,400.2) (1.0750,0)} -- cycle;
\addlegendentry{CORAL}
\node[font=\tiny, rotate=90, anchor=west, inner sep=1pt, text=black!75] at (axis cs:1.0000,400.2) {400};
\addplot[fill=cCoral, draw=none, line width=0.5pt, forget plot] coordinates {(1.9250,0) (1.9250,393.2) (2.0750,393.2) (2.0750,0)} -- cycle;
\node[font=\tiny, rotate=90, anchor=west, inner sep=1pt, text=black!75] at (axis cs:2.0000,393.2) {393};
\addplot[fill=cCoral, draw=none, line width=0.5pt, forget plot] coordinates {(2.9250,0) (2.9250,268.0) (3.0750,268.0) (3.0750,0)} -- cycle;
\node[font=\tiny, rotate=90, anchor=west, inner sep=1pt, text=black!75] at (axis cs:3.0000,268.0) {268};
\addplot[fill=cDelm, draw=none, line width=0.5pt] coordinates {(1.0950,0) (1.0950,333.0) (1.2450,333.0) (1.2450,0)} -- cycle;
\addlegendentry{DeLM}
\node[font=\tiny, rotate=90, anchor=west, inner sep=1pt, text=black!75] at (axis cs:1.1700,333.0) {333};
\addplot[fill=cDelm, draw=none, line width=0.5pt, forget plot] coordinates {(2.0950,0) (2.0950,212.9) (2.2450,212.9) (2.2450,0)} -- cycle;
\node[font=\tiny, rotate=90, anchor=west, inner sep=1pt, text=black!75] at (axis cs:2.1700,212.9) {213};
\addplot[fill=cDelm, draw=none, line width=0.5pt, forget plot] coordinates {(3.0950,0) (3.0950,178.0) (3.2450,178.0) (3.2450,0)} -- cycle;
\node[font=\tiny, rotate=90, anchor=west, inner sep=1pt, text=black!75] at (axis cs:3.1700,178.0) {178};
\addplot[fill=cSpec!55, draw=none, line width=0.5pt] coordinates {(1.2650,0) (1.2650,296.9) (1.4150,296.9) (1.4150,0)} -- cycle;
\addlegendentry{\toolName{}}
\node[font=\tiny, rotate=90, anchor=west, inner sep=1pt, text=black!75] at (axis cs:1.3400,296.9) {297};
\addplot[fill=cSpec!55, draw=none, line width=0.5pt, forget plot] coordinates {(2.2650,0) (2.2650,181.4) (2.4150,181.4) (2.4150,0)} -- cycle;
\node[font=\tiny, rotate=90, anchor=west, inner sep=1pt, text=black!75] at (axis cs:2.3400,181.4) {181};
\addplot[fill=cSpec!55, draw=none, line width=0.5pt, forget plot] coordinates {(3.2650,0) (3.2650,167.1) (3.4150,167.1) (3.4150,0)} -- cycle;
\node[font=\tiny, rotate=90, anchor=west, inner sep=1pt, text=black!75] at (axis cs:3.3400,167.1) {167};
\end{axis}
\end{tikzpicture}
\caption{\textbf{Peak context per agent} (Claude Code, Opus~5.5, four agents per multi-agent system). Each agent's largest prompt, averaged over agents, runs and tasks. Native subagents count only the main agent. No run compacted its context.}
\label{fig:context}
\end{figure}

Splitting a task also keeps each agent's context short. We measure an agent's \emph{peak context}, the largest prompt across its model calls including cached tokens, averaged over agents, runs, and tasks (for native subagents, the main agent only). With four agents (Figure~\ref{fig:context}), a \toolName agent peaks at 297K, 181K, and 167K tokens on Terminal-Bench Science, DeepSWE, and Lean (0.71$\times$, 0.53$\times$, and 0.66$\times$ a single agent), remaining below a single agent on every task. Whereas a single agent accumulates every file, tool output, and failed attempt of every subtask in one context, a \toolName agent keeps only its own subtasks and the shared results it reads, not the work behind them. \toolName's peak context is also below DeLM's and CORAL's on every benchmark. On Lean, the main agent of native subagents has a slightly shorter context (159K vs.\ 167K) because it waits for each subagent to finish a lemma and receives only a short summary. A \toolName agent instead reads peers' drafts into its context to build on them early, trading a slightly longer context for lower latency (25.2 vs.\ 32.4 minutes, Table~\ref{tab:main}). Shorter context also explains part of the accuracy gain: models use information in the middle of a long prompt less reliably~\citep{liu2024lost}, and their accuracy degrades as the input grows~\citep{hsieh2024ruler,du2025contextlength}.

\section{Related Work}
\label{sec:related}

\paragraph{Multi-agent LLM systems.}
Agents cooperate through role-based pipelines \citep{hong2024metagpt,qian2024chatdev,wu2024autogen}, under an orchestrating agent \citep{hadfield2025multiagent,moonshot2026kimi,lin2026scaling}, or through a decentralized shared context, as in blackboard architectures \citep{erman1980hearsay}. DeLM \citep{mao2026delm} divides a task through a shared board and task queue, while CORAL \citep{qu2026coral} lets long-lived agents explore alternative solutions to an open-ended problem through persistent memory. Scaling studies find that such systems help on decomposable tasks and hurt on tightly coupled ones \citep{kim2025scaling,yuan2026moreisless,hadfield2025multiagent}. In all of these systems, consumers wait for producers to finish and thus face the dependency wall, which \toolName breaks by letting agents speculate on peers' unfinished drafts.

\paragraph{Parallelism and speculation for LLM agents.}
Speculative decoding checks a draft model's tokens against a larger model \citep{leviathan2023specdec,chen2023specsampling}, which is orthogonal to our work. For agents, LLM compilers, DAG executors and serving systems run only the ready frontier of the dependency graph in parallel \citep{kim2024llmcompiler,qin2025flashsearcher,lin2024parrot,luo2025autellix}, while asynchronous I/O overlaps tool execution with generation \citep{sui2026paralleltool,hooper2026specinteraction}. Speculative Actions predicts an agent's next API call with a fast model and pre-launches it \citep{ye2025specactions}, TomasuLLM runs a single agent's future tool calls out of order in copy-on-write overlays \citep{yu2026tomasullm}, and other systems speculate on actions, observations, plans and subgraphs, some with benefit-aware admission \citep{chen2026aospec,ro2025sherlock,guan2025dsp,shen2026dynbranch,liu2026macrocommit,fareed2026costaware,gandhi2026branch}. All of them speculate within one agent or workflow on a predicted next step that a single verifier checks once before committing. Across agents, the speculative input is instead a peer's draft, which needs no predictor but keeps changing: \toolName publishes drafts once usable and revises dependent work by merging changes rather than discarding it.

\paragraph{Speculation and recovery in computer systems.}
Value prediction, thread-level speculation and speculative file systems run consumers ahead of producers \citep{lipasti1996valuelocality,lipasti1996dataflow,sohi1995multiscalar,steffan1998tls,nightingale2005speculator} and recover by discarding work: misspeculated threads are squashed, Time Warp rolls back with anti-messages \citep{jefferson1985virtualtime}, and optimistic concurrency control aborts transactions that fail validation \citep{kung1981occ}. Selective re-execution, self-adjusting computation, build systems and REVISE recompute or propagate only what changed \citep{sarangi2005reslice,acar2002adaptive,mokhov2018buildsystems,qi2026revise}. \toolName's revision is closest to how version control and collaborative editing reconcile concurrent edits \citep{khanna2007diff3,ellis1989ot,shapiro2011crdt}, merging upstream updates against a common ancestor while preserving the consumer's work and context, with tests catching semantic errors a textual merge cannot.

\section{Limitation and Future Work}
\toolName currently gives each agent its own resources; when agents share a limited budget of model calls or machines, speculation should be combined with scheduling that prioritizes which dependent subtasks to start early. The number of agents could be chosen from the task's structure rather than fixed in advance, which post-training could help.





\section{Conclusion}
\label{sec:conclusion}

Agent swarms stop scaling at the dependency wall: once the independent work runs out, the remaining subtasks wait for their producers to finish. \toolName breaks the wall by letting agents speculate on their peers' unfinished drafts and, when a draft changes, delivering only the difference to each consumer, which merges it instead of rolling back. With four agents, \toolName is 2.34$\times$, 1.75$\times$, and 2.50$\times$ faster than a single agent on Terminal-Bench Science, DeepSWE, and Lean proofs without losing accuracy, and revising speculative work takes only 3--7\% of the cost.

\bibliography{reference}
\bibliographystyle{mlsys2025}

\appendix
\section{Selected Tasks}
\label{app:tasks}

Table~\ref{tab:tasks} lists the tasks selected in \S\ref{sec:eval} with their single-agent latency. Terminal-Bench Science and Lean tasks are selected by the latency of a single Claude Code agent (Opus~5.5), and DeepSWE tasks follow the selection of DeLM~\citep{mao2026delm}.

\begin{table}[!h]
\centering
\caption{\textbf{Selected tasks.} Latency is the mean of three single-agent Claude Code (Opus~5.5) runs, as in Table~\ref{tab:main}.}
\label{tab:tasks}
\footnotesize
\setlength{\tabcolsep}{6pt}
\renewcommand{\arraystretch}{1.05}
\scalebox{0.9}{%
\begin{tabular}{lr}
\toprule
\textbf{Task} & \textbf{Latency (min)} \\
\midrule
\rowcolor{benchrow}\multicolumn{2}{c}{\textbf{Terminal-Bench Science}~{\color{black!55}(11 tasks)}} \\
amr-poisson-optimize & 132.02 \\
energy-routing & 351.63 \\
finite-free-stam & 73.24 \\
hysteretic-aquifer-control & 138.77 \\
stacking-disorder-diffraction & 94.46 \\
inelastic-constitutive-discovery & 228.58 \\
masked-spherical-remap & 95.22 \\
rolling-shutter-oma & 216.36 \\
gen-turan-paths & 93.07 \\
leaky-bloch-meep & 134.90 \\
reactor-safety-control & 229.80 \\
\methodsep
\textit{Average} & 162.55 \\
\midrule
\rowcolor{benchrow}\multicolumn{2}{c}{\textbf{DeepSWE v1.1}~{\color{black!55}(10 tasks)}} \\
boa-hierarchical-evaluation-cancellation & 66.07 \\
dynamodb-toolbox-conditional-attribute-requirements & 45.77 \\
dynamodb-toolbox-lazy-recursive-schemas & 60.34 \\
happy-dom-abort-pending-body-reads & 29.76 \\
numba-stencil-boundary-modes & 30.64 \\
opa-template-string-reconstruction & 39.96 \\
oxvg-structural-selector-preservation & 62.90 \\
pebble-durability-wait-apis & 40.34 \\
scriggo-method-declarations & 84.47 \\
wasmi-trap-coredumps & 35.59 \\
\methodsep
\textit{Average} & 49.58 \\
\midrule
\rowcolor{benchrow}\multicolumn{2}{c}{\textbf{Lean proofs}~{\color{black!55}(6 tasks)}} \\
Erd\H{o}s \#150 & 33.02 \\
Erd\H{o}s \#650 & 61.35 \\
Erd\H{o}s \#755 & 53.07 \\
Erd\H{o}s \#1007 & 39.52 \\
Fourier/Fej\'er & 53.34 \\
Hopf--Rinow & 137.24 \\
\methodsep
\textit{Average} & 62.92 \\
\bottomrule
\end{tabular}%
}
\end{table}

\end{document}